\documentclass[journal]{new-aiaa}
\usepackage[utf8]{inputenc}
\usepackage{textcomp}

\usepackage{graphicx}
\usepackage{bm}
\usepackage{amsmath}
\usepackage{empheq}
\usepackage{placeins}
\usepackage{subcaption}
\usepackage{amsthm}
\usepackage{xcolor}
\usepackage{longtable,tabularx}
\definecolor{doiLinkBlue}{RGB}{0,153,221}
\hypersetup{colorlinks=true,citecolor=doiLinkBlue,linkcolor=doiLinkBlue,urlcolor=doiLinkBlue}
\newcommand{\figref}[1]{\hyperref[#1]{Fig.~\ref*{#1}}}

\newcommand{\figsref}[2]{\hyperref[#1]{Figs.~\ref*{#1}} and~\hyperref[#2]{\ref*{#2}}}

\newcommand{\tabref}[1]{\hyperref[#1]{Table~\ref*{#1}}}

\ifdefined\mathindent\else\newlength{\mathindent}\fi

\makeatletter
\renewcommand\paragraph{\@startsection{paragraph}{4}{\z@}%
  {1.25ex \@plus1ex \@minus.2ex}{0.8ex}{\normalfont\bfseries}}
\makeatother

\theoremstyle{definition}
\newtheorem{remark}{Remark}
\theoremstyle{plain}
\newtheorem{theorem}{Theorem}

\newtheorem{lemma}[theorem]{Lemma}

\title{Unified Constraint-Embedded Dynamic Inversion for Multi-Envelope Trajectory Tracking of Unmanned Airships}

\author{Rongwei Liang\footnote{Ph.D. Student, Mechanical Engineering Department; rongwei.liang@student.nmt.edu.}
and Mostafa Hassanalian\footnote{Associate Professor, Mechanical Engineering Department; mostafa.hassanalian@nmt.edu (Corresponding Author).}}
\affil{New Mexico Institute of Mining and Technology, Socorro, New Mexico 87801}

\begin{document}

\maketitle

\begin{abstract}
This paper addresses constrained trajectory tracking of unmanned airships subject to strong dynamic coupling, model uncertainty, actuator admissibility requirements, and wind disturbances. Existing prescribed-performance, barrier-function, and safety-filter designs typically handle tracking-error constraints, physical state envelopes, and rate limits in separate layers, making it difficult to guarantee their compatibility with body-frame force and moment realization. To address this problem, a composite-barrier dynamic inversion framework is proposed. The method embeds tracking-error, output-envelope, and inertial-rate constraints into a unified barrier-coordinate representation, designs an admissible acceleration command in the transformed space, and maps it to generalized force and moment inputs through nonlinear dynamic inversion. In addition, a smooth adaptive robust term is designed to compensate for bounded lumped disturbances without requiring known disturbance magnitudes. Lyapunov analysis proves boundedness of the transformed states, adaptive estimate, acceleration command, and force/moment input, and establishes forward invariance of the original tracking-error, output, and rate constraint sets with asymptotic tracking convergence. Full six-degree-of-freedom simulations under transient gust disturbances show strict constraint satisfaction and bounded actuation. Compared with output-barrier, tracking-error-barrier, and safety-braked proportional-derivative baselines, the proposed controller shows lower post-gust position errors, faster transient recovery, and stricter maintenance of the prescribed motion envelopes.
\end{abstract}

\section{Introduction}

\label{Introduction}

\lettrine{U}{nmanned} airships and high-altitude platform systems (HAPS) have attracted sustained interest as long-endurance aerial platforms for observation, communication relay, and emergency-response missions~\cite{young2009overview,tozer2001high,mohammed2011role}. These missions usually require persistent low-speed operation over long durations. During such operation, the vehicle must remain within prescribed motion envelopes throughout the mission~\cite{huang2009emergency,xing2021high}. These envelopes impose direct limits on the admissible evolution of position, attitude, and inertial rates.  Accordingly, the control design must account not only for path-following accuracy, but also for constraint satisfaction during both transient and steady-state phases. However, this requirement becomes more demanding in the presence of model uncertainty and wind disturbances~\cite{zuo2022survey}. These effects can amplify transient tracking errors, distort the predicted force and moment demand, and may even drive the vehicle outside the prescribed motion envelopes.

In airship flight, the large hull volume, low flight speed, and strong dependence on buoyancy and aerodynamic effects further make transient responses sensitive to environmental and modeling variations~\cite{wang2010modeling}. In such cases, a command that improves nominal tracking may still cause undesirable envelope excursions if constraint enforcement is introduced only as a secondary correction~\cite{chen2012composite}. This is because a post hoc constraint correction may alter the commanded motion without accounting for the force and moment required to realize it, while an aggressive tracking correction may drive other channels closer to their limits~\cite{yang2013station}. Hence, a suitable tracking control approach should therefore coordinate error regulation, envelope preservation, and force/moment realization within the same design process.

Existing airship control methods have improved tracking accuracy, robustness, and constraint handling from different perspectives.  Backstepping designs provide Lyapunov-stable hover and underactuated path-following control through recursive virtual commands~\cite{azinheira2006airship,azinheira2009backstepping}.  Sliding-mode controllers enhance disturbance rejection~\cite{yao2018trajectory}, while model predictive approaches incorporate input and state constraints through optimization and compensation mechanisms~\cite{yuan2020trajectory}.  Barrier Lyapunov and prescribed-performance controllers further impose transient and state bounds through constrained transformations~\cite{yuan2021error,sun2023prescribed,liran2025enhancing,liang2026adaptive,sun2025elliptical}.  Nevertheless, these methods typically emphasize one part of the constrained-tracking problem at a time, leaving tracking regulation, envelope enforcement, and force/moment realization only indirectly coordinated.

The remaining limitation is how constraints are represented before command realization.  In nonlinear control, funnel and prescribed performance methods enforce tracking-error bounds through prescribed envelopes~\cite{ilchmann2009performance,bechlioulis2008robust}, while monotone tube and time-varying boundary methods further shape transient evolution through adaptive performance envelopes~\cite{shi2024enhancing}.  Recent prescribed performance extensions address predefined-time guarantees, constrained input funnels, and full-state constraint enforcement~\cite{zhang2024approximation,berger2024input,chen2024predefined}.  Barrier-Lyapunov and neural dynamic surface methods enforce output or full-state constraints in uncertain MIMO systems through barrier energy functions and constrained transformations~\cite{tee2009barrier,yu2019barrier,yuan2021prescribed,wei2019adaptive}.  These developments motivate a constraint representation that can be linked directly to dynamic-inversion-based force/moment synthesis.

Another related route is to enforce constraint satisfaction through admissible-input conditions.  Control barrier functions (CBFs) establish forward invariance by restricting the allowable control input, most often through quadratic programs~\cite{ames2017control}.  Nonlinear dynamic inversion, in contrast, maps desired acceleration-level behavior into body-frame force and moment commands through the vehicle dynamics~\cite{enns1994dynamic}.  For airship tracking, these two mechanisms address complementary aspects of the problem: CBFs are commonly used as safety filters, whereas dynamic inversion realizes motion commands.  Recent barrier-function and universal-constraint formulations extend constraint embedding to nonlinear, dynamic, and state-dependent settings~\cite{zhao2020unified,li2024composite,zhang2026universal}; however, they do not directly provide a barrier-coordinate realization that simultaneously handles tracking-error, output-envelope, and rate constraints within a MIMO dynamic-inversion controller.

Motivated by these limitations, this paper proposes a composite-barrier dynamic inversion (CBDI) framework for constrained trajectory tracking of 6-DOF unmanned airships.  The proposed formulation embeds tracking-error, output-envelope, and inertial-rate constraints into transformed coordinates, designs a constraint-compatible acceleration command, and maps it to body-frame force and moment inputs through nonlinear dynamic inversion.  In this way, constraint preservation, tracking regulation, and force/moment realization are coordinated within a single control structure.  The main contributions are summarized as follows:
\begin{enumerate}
    \item A composite-barrier coordinate transformation is developed to encode tracking-error, output-envelope, and inertial-rate constraints in a single nonsingular transformed space.  This construction makes the three constraint channels compatible before force/moment realization, while avoiding treating them through separate constraint layers.

    \item A CBDI controller is constructed by combining a barrier-compatible inertial-rate command, a transformed rate-coordinate filter, an adaptive robust acceleration law, and a dynamic-inversion force/moment map.  The resulting design converts constraint-consistent acceleration commands into body-frame inputs without recursive backstepping or online optimization-based safety filtering.

    \item A Lyapunov-based analysis is established for the closed-loop transformed system.  The analysis proves boundedness of the transformed states, adaptive estimate, acceleration command, and force/moment input; establishes forward invariance of the original tracking-error, output, and rate constraint sets; and shows asymptotic convergence of the physical tracking error.  Full 6-DOF simulations under wind disturbance and model uncertainty further validate strict constraint satisfaction and improved transient recovery.
\end{enumerate}

The remainder of this paper is organized as follows. Section~\ref{sec:model} introduces the airship dynamic model and constraint formulation. Section~\ref{sec:ucbf_ubf_di_synthesis} develops the proposed CBDI control design and stability analysis. Section~\ref{sec:sim} presents simulation results. Section~\ref{sec:conclusion} concludes the paper.

%%%%%%%%%%%%%%%%%%%%%%%%%%%%%%%%%%%%%%%%%%%%%%%%%%%%%%%%%%%%%%

\section{Airship Dynamics and Constraint Formulation}\label{sec:model}

\begin{lemma}[Smoothing inequality~\cite{zhang2024global}]
    \label{lem:smooth_robust_residual}
    For any $a\ge0$ and $b>0$, the following bound holds:
    \begin{equation*}
        0\le a-\frac{a^2}{\sqrt{a^2+b^2}}< b .
    \end{equation*}
\end{lemma}

\subsection{Reference Frames and Kinematics}

The airship motion is described with respect to an Earth-fixed inertial frame $\mathcal F_E=\{O_E,X_E,Y_E,Z_E\}$ and a hull-fixed body frame $\mathcal F_B=\{O_B,X_B,Y_B,Z_B\}$, as shown in Fig.~\ref{fig:airship_frames}. The origin of $\mathcal F_B$ is placed at the center of volume, and $\bm r_C=[x_C,y_C,z_C]^{\mathrm T}$ denotes the displacement from the center of volume to the center of gravity. The configuration is described by the position vector $\bm\zeta=[x,y,z]^{\mathrm T}\in\mathbb R^3$ and the Euler-angle vector $\bm\gamma=[\phi,\theta,\psi]^{\mathrm T}\in\mathbb R^3$, corresponding to roll, pitch, and yaw, all expressed with respect to $\mathcal F_E$. The associated translational velocity $\bm v=[u,v,w]^{\mathrm T}$ and angular velocity $\bm\omega=[p,q,r]^{\mathrm T}$ are represented in $\mathcal F_B$. We write $\bm\eta=[\bm\zeta^{\mathrm T},\bm\gamma^{\mathrm T}]^{\mathrm T}$ and $\bm\nu_B=[\bm v^{\mathrm T},\bm\omega^{\mathrm T}]^{\mathrm T}$.

\begin{center}
    \includegraphics[width=0.75\textwidth]{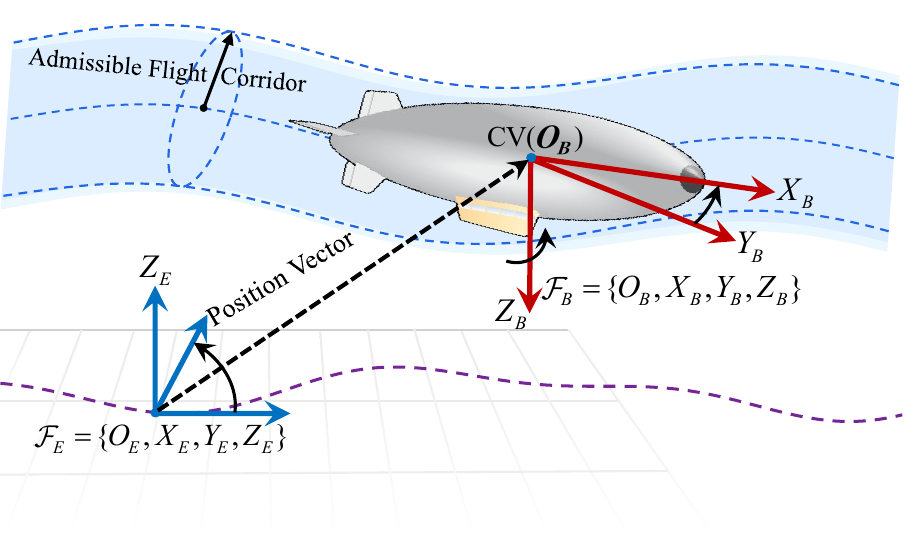}
    \vspace{-3em}
    \captionof{figure}{Schematic diagram of the unmanned airship and the reference frames.}
    \label{fig:airship_frames}
\end{center}

Under the rigid-body assumption and neglecting aeroelastic effects, the kinematic relation between the inertial configuration rate and the body-frame generalized velocity is written as
\begin{equation}
    \dot{\bm\eta}
    =
    \begin{bmatrix}
        \dot{\bm\zeta} \\
        \dot{\bm\gamma}
    \end{bmatrix}
    =\bm R(\bm\gamma)\bm\nu_B
    =
    \begin{bmatrix}
        \bm R_\zeta(\bm\gamma) & \bm 0_{3\times3}        \\
        \bm 0_{3\times3}       & \bm R_\gamma(\bm\gamma)
    \end{bmatrix}
    \begin{bmatrix}
        \bm v \\
        \bm\omega
    \end{bmatrix},
    \label{eq:kinematics}
\end{equation}
where $\bm R_\zeta(\bm\gamma)\in SO(3)$ maps body-frame translational velocity to inertial position rate and $\bm R_\gamma(\bm\gamma)\in\mathbb R^{3\times3}$ maps body angular velocity to Euler-angle rate. Their explicit forms are
\begin{equation*}
    \bm R_\zeta(\bm\gamma) =
    \begin{bmatrix}
        c\theta c\psi & s\phi s\theta c\psi-c\phi s\psi & c\phi s\theta c\psi+s\phi s\psi \\
        c\theta s\psi & s\phi s\theta s\psi+c\phi c\psi & c\phi s\theta s\psi-s\phi c\psi \\
        -s\theta      & s\phi c\theta                   & c\phi c\theta
    \end{bmatrix},
\end{equation*}
\begin{equation}
    \bm R_\gamma(\bm\gamma) =
    \begin{bmatrix}
        1 & s\phi t\theta & c\phi t\theta \\
        0 & c\phi         & -s\phi        \\
        0 & s\phi/c\theta & c\phi/c\theta
    \end{bmatrix},
    \label{eq:airship_kinematic_matrices}
\end{equation}
here $s(\cdot)$, $c(\cdot)$, and $t(\cdot)$ denote the sine, cosine, and tangent functions, respectively. Since $\bm R_\gamma$ contains terms divided by $\cos\theta$, the admissible attitude set used later keeps the pitch angle away from the Euler singularity at $\cos\theta=0$.

\subsection{Airship Dynamics with Added Mass and Inertia Effects}

Owing to its large envelope volume, a stratospheric airship interacts strongly with the surrounding air, so hull acceleration induces non-negligible added mass and added inertia. Consequently, the translational and rotational motions are coupled through both rigid-body dynamics and fluid structure interaction. The body-frame Newton--Euler dynamics are written as
\begin{equation}
    \bm M\dot{\bm\nu}_B+\bm N(\bm v, \bm \omega)
    =\bm F_{\mathrm{GB}}+\bm F_{\mathrm{Aero}}+\bm\tau+\bm\Delta,
    \label{eq:dynamics_full}
\end{equation}
where $\bm M\in\mathbb R^{6\times6}$ is the generalized inertia matrix, $\bm N(\bm v,\bm\omega)\in\mathbb R^6$ collects the Coriolis and centripetal coupling terms, $\bm\tau=[\tau_1,\ldots,\tau_6]^{\mathrm T}$ is the generalized force and moment input, and $\bm\Delta\in\mathbb R^6$ denotes a lumped disturbance accounting for unmodeled dynamics, parameter uncertainties, imperfect aerodynamic modeling, and external environmental disturbances. The gravity--buoyancy and aerodynamic load vectors are decomposed as
\begin{equation}
    \begin{aligned}
        \bm F_{\mathrm{GB}}
         & =
        \begin{bmatrix}
            \bm f_g-\bm f_b \\
            \bm m_g+\bm m_b
        \end{bmatrix},
         &
        \bm F_{\mathrm{Aero}}
         & =
        \begin{bmatrix}
            \bm f_a \\
            \bm m_a
        \end{bmatrix},
    \end{aligned}
    \label{eq:force_decomposition}
\end{equation}
where $\bm f_g$ and $\bm m_g$ denote the gravitational force and moment, $\bm f_b$ and $\bm m_b$ denote the buoyancy force and moment, and $\bm f_a$ and $\bm m_a$ denote the aerodynamic force and moment, respectively. The generalized inertia matrix has the rigid-body plus added-mass structure
\begin{equation}
    \bm M=
    \begin{bmatrix}
        m\bm I_{3\times3}+\bm M_A & -m\bm S(\bm r_C) \\
        m\bm S(\bm r_C)           & \bm J_0+\bm J_A
    \end{bmatrix},
    \label{eq:airship_inertia_matrix}
\end{equation}
where $m$ is the airship mass, $\bm J_0$ is the rigid-body inertia tensor about the center of gravity, and $\bm M_A$ and $\bm J_A$ are the added translational and rotational inertia matrices. The vector $\bm r_C=[x_C,y_C,z_C]^{\mathrm T}$ denotes the displacement from the center of volume to the center of gravity. The operator $\bm S(\bm r_C)$ denotes the skew-symmetric cross-product matrix generated by $\bm r_C$ and is defined as
\begin{equation}
    \bm S(\bm r_C)=
    \begin{bmatrix}
        0    & -z_C & y_C  \\
        z_C  & 0    & -x_C \\
        -y_C & x_C  & 0
    \end{bmatrix}.
    \label{eq:skew_symmetric_matrix}
\end{equation}
The nominal Coriolis and centripetal coupling vector in the airship dynamics is written as
\begin{equation}
    \bm N(\bm v, \bm \omega)=
    \begin{bmatrix}
        (m\bm I_3+\bm M_A)(\bm\omega\times\bm v)+m\bm\omega\times(\bm\omega\times\bm r_C) \\
        \bm\omega\times(\bm J_0\bm\omega)+m\bm r_C\times(\bm\omega\times\bm v)
    \end{bmatrix}.
    \label{eq:airship_velocity_coupling}
\end{equation}

\begin{remark}
    The disturbance term $\bm\Delta$ in~\eqref{eq:dynamics_full} is introduced to collect residual generalized force and moment components that are not represented by the nominal model.  These components may arise from wind-induced aerodynamic variations, imperfect knowledge of the added-mass and inertia parameters, unmodeled coupling terms, and residual errors in the aerodynamic load model.  For stratospheric airships, such effects are particularly relevant because the ambient wind velocity can be comparable to the vehicle speed, and the large hull volume makes accurate identification of fluid-inertia and aerodynamic parameters difficult.
\end{remark}

\noindent \textbf{Assumption 1.}
The generalized inertia matrix $\bm M$ is known, nonsingular, and uniformly positive definite on the operating region.  The nominal terms $\bm N$, $\bm F_{\mathrm{GB}}$, and $\bm F_{\mathrm{Aero}}$ used for dynamic inversion are available and bounded on the operating region.  The residual modeling error, external disturbance, and unmodeled dynamics are collected in a lumped disturbance $\bm\Delta$ that is bounded on the operating region.

\subsection{Reference Motion and Tracking Errors}

Let $\mathcal I$ denote the time domain of interest, with $\mathcal I=[0,\infty)$ for the asymptotic analysis and $\mathcal I=[0,T_f]$ for the finite-duration mission study.  The desired motion is $\bm\eta_d(t)=[\bm\zeta_d^{\mathrm T}(t),\bm\gamma_d^{\mathrm T}(t)]^{\mathrm T}\in\mathbb R^6$ and is assumed to be an admissible flight primitive.  The inertial tracking error and inertial rate error are
\begin{equation}
    \bm e=\bm\eta-\bm\eta_d,
    \qquad
    \bm e_v=\dot{\bm\eta}-\dot{\bm\eta}_d .
    \label{eq:tracking_error_definitions}
\end{equation}
Differentiating the kinematic relation~\eqref{eq:kinematics} gives the inertial acceleration error dynamics
\begin{equation}
    \dot{\bm e}_v
    =
    \bm R(\bm\gamma)\dot{\bm\nu}_B
    +\dot{\bm R}(\bm\gamma,\dot{\bm\gamma})\bm\nu_B
    -\ddot{\bm\eta}_d .
    \label{eq:tracking_error_acceleration}
\end{equation}

\subsection{Tracking, Output, and Rate Constraints}

The constrained tracking task is encoded by three componentwise boundary pairs.  The bounds $\bm H_l(t)<\bm 0<\bm H_h(t)$ prescribe the admissible tracking-error tube and the associated transient performance.  The bounds $\bm F_{1l}(t)<\bm F_{1h}(t)$ define the admissible position--attitude corridor, while $\bm F_{2l}(t)<\bm 0<\bm F_{2h}(t)$ defines the admissible inertial-rate corridor.  Together, these pairs specify the kinematic safety envelope for the tracking problem.

Here, the full-state envelope is imposed on the inertial kinematic state $(\bm\eta,\dot{\bm\eta})$.  This representation is equivalent to the natural airship state description $(\bm\eta,\bm\nu_B)$ on the selected attitude corridor, since $\dot{\bm\eta}=\bm R(\bm\gamma)\bm\nu_B$ and $\bm\nu_B=\bm R^{-1}(\bm\gamma)\dot{\bm\eta}$ with bounded $\bm R(\bm\gamma)$ and $\bm R^{-1}(\bm\gamma)$.  The rate corridor can therefore be specified in inertial position-rate and Euler-rate coordinates while retaining boundedness of the corresponding body-frame generalized velocity.  The pitch component of the attitude corridor is kept uniformly away from the Euler singularity by requiring $-\pi/2+\delta_\theta < F_{1l,5}(t) < F_{1h,5}(t) < \pi/2-\delta_\theta$ for some $\delta_\theta>0$. The corresponding admissible sets are
\begin{equation}
    \left\{
    \begin{aligned}
        \mathcal D_e(t)
         & =
        \{\bm e\in\mathbb R^6\mid
        \bm H_l(t)<\bm e<\bm H_h(t)\},         \\
        \mathcal D_\eta(t)
         & =
        \{\bm\eta\in\mathbb R^6\mid
        \bm F_{1l}(t)<\bm\eta<\bm F_{1h}(t)\}, \\
        \mathcal D_{\dot\eta}(t)
         & =
        \{\dot{\bm\eta}\in\mathbb R^6\mid
        \bm F_{2l}(t)<\dot{\bm\eta}<\bm F_{2h}(t)\}.
    \end{aligned}
    \right.
    \label{eq:admissible_sets}
\end{equation}
The constrained motion is required to satisfy, for all $t\in\mathcal I$,
\begin{equation}
    \bm e(t)\in\mathcal D_e(t),\qquad
    \bm\eta(t)\in\mathcal D_\eta(t),\qquad
    \dot{\bm\eta}(t)\in\mathcal D_{\dot\eta}(t) .
    \label{eq:combined_constraints}
\end{equation}
The reference motion is assumed to remain in the strict interior of the output and rate corridors.  Thus, for some componentwise margins $\bm\varepsilon_\eta\in\mathbb R_{>0}^6$, $\bm\varepsilon_v\in\mathbb R_{>0}^6$, and
\begin{equation}
    \begin{aligned}
        \bm F_{1l}(t)+\bm\varepsilon_\eta
         & <
        \bm\eta_d(t)
        <
        \bm F_{1h}(t)-\bm\varepsilon_\eta, \\
        \bm F_{2l}(t)+\bm\varepsilon_v
         & <
        \dot{\bm\eta}_d(t)
        <
        \bm F_{2h}(t)-\bm\varepsilon_v,
    \end{aligned}
    \label{eq:reference_strict_feasibility}
\end{equation}

\begin{remark}
    For each channel $i$, the tracking-error tube implies $\eta_{d,i}+H_{l,i}<\eta_i<\eta_{d,i}+H_{h,i}$, while the output corridor requires $F_{1l,i}<\eta_i<F_{1h,i}$.  The two intervals are compatible whenever $\max\{F_{1l,i},\eta_{d,i}+H_{l,i}\}<\min\{F_{1h,i},\eta_{d,i}+H_{h,i}\}$.  Under the strict reference-admissibility condition and the sign convention $H_{l,i}<0<H_{h,i}$, this compatibility condition is automatically satisfied because $\eta_{d,i}$ lies in the interior of both intervals.  Thus, prescribing a tracking-error tube does not impose an additional output-corridor feasibility condition, and the two constraints are coupled only through the composite-barrier coordinate introduced below.
\end{remark}

\subsection{Composite-Barrier Coordinate Transformation}

The tracking, output, and rate constraints are encoded by channelwise barrier coordinates.  For each $i=1,\ldots,6$, define
\begin{subequations}
    \label{eq:constraint_coordinates}
    \begin{align}
        \xi_{e,i} & = \rho_i(t,e_i,\eta_i)e_i,
        \label{eq:constraint_coordinate_xie}   \\
        \rho_i    & =
        \frac{1}{4}\!\left(
        \frac{H_{l,i}}{H_{l,i}-e_i}
        +\frac{H_{h,i}}{H_{h,i}-e_i}
        \right.\nonumber                       \\
                  & \hspace{2.5em}\left.
        +\frac{F_{1l,i}+\ell_{l,i}}{F_{1l,i}-\eta_i}
        +\frac{F_{1h,i}+\ell_{h,i}}{F_{1h,i}-\eta_i}
        \right),
        \label{eq:constraint_coordinate_rho}   \\
        \xi_{v,i} & =
        \frac{F_{2l,i}F_{2h,i}\dot\eta_i}
        {(F_{2l,i}-\dot\eta_i)(F_{2h,i}-\dot\eta_i)},
        \label{eq:constraint_coordinate_xiv}
    \end{align}
\end{subequations}
the offsets $\ell_{l,i}$ and $\ell_{h,i}$ are chosen so that $F_{1l,i}(t)+\ell_{l,i}<0$ and $F_{1h,i}(t)+\ell_{h,i}>0$ on $\mathcal I$.  The coordinate $\xi_{e,i}$ is singular at both the tracking-error tube and the output corridor, while $\xi_{v,i}$ is imposed directly on the physical inertial rate $\dot\eta_i$.  Thus the tracking, output, and rate bounds enter the transformation through distinct constraint channels. Inside $\mathcal D_e(t)\cap\mathcal D_\eta(t)$, the sign conventions give
\begin{equation}
    \begin{aligned}
         & H_{l,i}<e_i<H_{h,i},
        \qquad
        H_{l,i}<0<H_{h,i},           \\
         & F_{1l,i}<\eta_i<F_{1h,i},
        \qquad
        F_{1l,i}+\ell_{l,i}<0<F_{1h,i}+\ell_{h,i}.
    \end{aligned}
    \label{eq:rho_sign_conditions}
\end{equation}
Consequently, all four fractions in $\rho_i$ are positive, namely $\displaystyle \frac{H_{l,i}}{H_{l,i}-e_i}>0$, $\displaystyle \frac{H_{h,i}}{H_{h,i}-e_i}>0$, $\displaystyle \frac{F_{1l,i}+\ell_{l,i}}{F_{1l,i}-\eta_i}>0$, and $\displaystyle \frac{F_{1h,i}+\ell_{h,i}}{F_{1h,i}-\eta_i}>0$. Hence $\rho_i(t,e_i,\eta_i)>0$ for all $(e_i,\eta_i)\in\mathcal D_{e,i}(t)\times\mathcal D_{\eta,i}(t)$. The singular behavior of the transformed coordinates is
\begin{subequations}
    \label{eq:constraint_coordinate_blowup}
    \begin{align}
         & |\xi_{e,i}| \to \infty
        \quad \text{if} \quad
        \begin{aligned}[t]
            e_i    & \to H_{l,i}\ \text{or}\ H_{h,i},   \\
            \eta_i & \to F_{1l,i}\ \text{or}\ F_{1h,i};
        \end{aligned}
        \label{eq:constraint_coordinate_blowup_xie} \\
         & |\xi_{v,i}| \to \infty
        \quad \text{if} \quad
        \dot\eta_i \to F_{2l,i}\ \text{or}\ F_{2h,i}.
        \label{eq:constraint_coordinate_blowup_xiv}
    \end{align}
\end{subequations}

For the tracking-error boundaries, the conclusion follows directly from the first two fractions in $\rho_i$.  For the output boundaries, the factor $e_i$ in $\xi_{e,i}=\rho_i e_i$ does not cancel the singularity.  Indeed, if $\eta_i\to F_{1l,i}$ or $\eta_i\to F_{1h,i}$, then
\begin{equation}
    e_i
    =
    \eta_i-\eta_{d,i}
    \to
    F_{1l,i}-\eta_{d,i}
    \quad\text{or}\quad
    F_{1h,i}-\eta_{d,i},
    \label{eq:output_boundary_error_limits}
\end{equation}
respectively.  By~\eqref{eq:reference_strict_feasibility}, these limits satisfy
\begin{equation}
    F_{1l,i}-\eta_{d,i}
    \le
    -\varepsilon_{\eta,i}<0,
    \qquad
    F_{1h,i}-\eta_{d,i}
    \ge
    \varepsilon_{\eta,i}>0,
    \label{eq:output_boundary_error_separation}
\end{equation}
and therefore remain separated from zero.  Thus $|\xi_{e,i}|\to\infty$ whenever the output boundary is approached. Let $\bm\xi_e=[\xi_{e,1},\ldots,\xi_{e,6}]^{\mathrm T}$ and $\bm\xi_v=[\xi_{v,1},\ldots,\xi_{v,6}]^{\mathrm T}$.  For strictly admissible initial conditions, boundedness of $\bm\xi_e$ and $\bm\xi_v$ excludes finite-time contact with any tracking-error, output, or rate boundary.  Equivalently, if $\bm\xi_e,\bm\xi_v\in L_\infty$ on a maximal strict-interior interval, then the original constraint sets in~\eqref{eq:combined_constraints} are forward invariant on that interval.

\begin{remark}
    The composite-barrier transformation is structurally compatible with nominal dynamic inversion.  When the constraint intervals are relaxed, i.e., $H_{l,i}=-H_{h,i}\to-\infty$, $F_{1l,i}=-F_{1h,i}\to-\infty$, and $F_{2l,i}=-F_{2h,i}\to-\infty$, the scaling satisfies $\rho_i\to1$, so that $\xi_{e,i}\to e_i$ and $\xi_{v,i}\to\dot\eta_i$.  Thus, the proposed transformation reduces to the standard tracking and inertial-rate coordinates in the unconstrained limit.
\end{remark}

\noindent \textbf{Assumption 2.}
The reference motion $\bm\eta_d$ is twice continuously differentiable on $\mathcal I$, and $\bm\eta_d$, $\dot{\bm\eta}_d$, and $\ddot{\bm\eta}_d$ are bounded.  The boundary functions $\bm H_l$, $\bm H_h$, $\bm F_{1l}$, $\bm F_{1h}$, $\bm F_{2l}$, and $\bm F_{2h}$ are twice continuously differentiable, bounded, and have bounded derivatives up to second order.  For every $i=1,\ldots,6$ and $t\in\mathcal I$, they satisfy $H_{l,i}(t)<0<H_{h,i}(t)$, $F_{1l,i}(t)<F_{1h,i}(t)$, and $F_{2l,i}(t)<0<F_{2h,i}(t)$ with uniformly positive corridor widths. Equivalently, there exist positive constants $\underline H_{l,i}$, $\underline H_{h,i}$, $\underline F_{1,i}$, and $\underline F_{2,i}$ such that $-H_{l,i}(t)\ge\underline H_{l,i}$, $H_{h,i}(t)\ge\underline H_{h,i}$, $F_{1h,i}(t)-F_{1l,i}(t)\ge\underline F_{1,i}$, and $F_{2h,i}(t)-F_{2l,i}(t)\ge\underline F_{2,i}$ on $\mathcal I$.

\vspace{0.5em}

\noindent \textbf{Assumption 3.}
The attitude corridor is contained in a compact nonsingular Euler-angle set.  In particular, the pitch bounds satisfy $-\pi/2+\delta_\theta < F_{1l,5}(t) < F_{1h,5}(t) < \pi/2-\delta_\theta$ for some $\delta_\theta>0$.  Hence $\bm R(\bm\gamma)$ and $\bm R^{-1}(\bm\gamma)$ are well defined and bounded on the admissible corridor.  Since $\bm\gamma$ and $\dot{\bm\gamma}$ are also bounded there, $\dot{\bm R}(\bm\gamma,\dot{\bm\gamma})$ is bounded on the operating region.

\emph{\textbf{Control Objective}.}  Under the above assumptions, design the generalized force and moment input $\bm\tau(t)$ such that, for every initial condition in the strict admissible set, the closed-loop transformed coordinates remain bounded and the tracking-error, output, and rate constraint sets in~\eqref{eq:combined_constraints} are forward invariant.  For the asymptotic analysis on $\mathcal I=[0,\infty)$, the tracking control error is required to satisfy $\bm e(t)\to\bm0$.  The resulting force and moment command should also remain bounded within the nonsingular Euler-angle corridor.

\section{Composite-Barrier Dynamic Inversion (CBDI) Control Synthesis}
\label{sec:ucbf_ubf_di_synthesis}

The CBDI synthesis embeds the composite-barrier coordinates of Sec.~\ref{sec:model} into an inertial acceleration loop and realizes the resulting command through the body-frame Newton--Euler dynamics.  The derivation proceeds through the differential barrier structure, a barrier-compatible inertial-rate command, a robust transformed-rate acceleration law, and the dynamic inversion map to the generalized force and moment input $\bm\tau$.

\subsection{Differential Structure of the Composite-Barrier Coordinates}
\label{subsec:ucbf_ubf_differential_structure}

Let $\bm\xi_e=[\xi_{e,1},\ldots,\xi_{e,6}]^{\mathrm T}$ and $\bm\xi_v=[\xi_{v,1},\ldots,\xi_{v,6}]^{\mathrm T}$ denote the stacked barrier coordinates.  For each channel,
\begin{equation}
    \left\{
    \begin{aligned}
        \xi_{e,i} & =\rho_i(t,e_i,\eta_i)e_i,            \\
        e_i       & =\eta_i-\eta_{d,i},                  \\
        e_{v,i}   & =\dot e_i=\dot\eta_i-\dot\eta_{d,i}.
    \end{aligned}
    \right.
    \label{eq:channel_error_definitions}
\end{equation}
Differentiating $\xi_{e,i}=\rho_i e_i$ gives $\dot\xi_{e,i}=\dot\rho_i e_i+\rho_i\dot e_i$, where $\displaystyle \dot\rho_i=\frac{\partial\rho_i}{\partial e_i}\dot e_i+\frac{\partial\rho_i}{\partial\eta_i}\dot\eta_i+\frac{\partial\rho_i}{\partial t}$. Thus,
\begin{equation}
    \begin{aligned}
        \dot\xi_{e,i}
         & =
        \left(
        \rho_i+e_i\frac{\partial\rho_i}{\partial e_i}
        \right)\dot e_i
        +
        e_i\frac{\partial\rho_i}{\partial\eta_i}\dot\eta_i
        +
        e_i\frac{\partial\rho_i}{\partial t} .
    \end{aligned}
    \label{eq:xie_chain_rule_grouped}
\end{equation}
Define a tracking-error coefficient $\pi_{e,i}$ and an output-envelope coefficient $\pi_{\eta,i}$ as follows:
\begin{equation}
    \left\{
    \begin{aligned}
        \pi_{e,i}
         & :={}
        \rho_i
        +\frac{e_i}{4}
        \left[
            \frac{H_{l,i}}{(H_{l,i}-e_i)^2}
            +\frac{H_{h,i}}{(H_{h,i}-e_i)^2}
        \right] \\
        \pi_{\eta,i}
         & :={}
        \frac{e_i}{4}
        \left[
            \frac{F_{1l,i}+\ell_{l,i}}{(F_{1l,i}-\eta_i)^2}
            +\frac{F_{1h,i}+\ell_{h,i}}{(F_{1h,i}-\eta_i)^2}
            \right]
    \end{aligned}
    \right.
    \label{eq:ucbf_partial_derivatives}
\end{equation}
Then the effective tracking-error slope is $s_{e,i}:=\pi_{e,i}+\pi_{\eta,i}$, and its positive form is
\begin{samepage}
    \begingroup
    \setlength{\mathindent}{0pt}
    \newcommand{\eqleft}{\hspace{-1.4em}=}
    \newcommand{\plusleft}{\hspace{-0.7em}+}
    \newcommand{\contleft}{\hspace{1.2em}}
    \newcommand{\cbtightplus}{\mspace{-2mu}+\mspace{-2mu}}
    \begin{align}
        s_{e,i}
         & :={}
        \pi_{e,i}+\pi_{\eta,i}
        \notag              \\
         & \eqleft
        \frac{1}{4}
        \left[
            \frac{H_{l,i}}{H_{l,i}-e_i}
            \cbtightplus\frac{H_{h,i}}{H_{h,i}-e_i}
            \cbtightplus\frac{F_{1l,i}+\ell_{l,i}}{F_{1l,i}-\eta_i}
            \cbtightplus\frac{F_{1h,i}+\ell_{h,i}}{F_{1h,i}-\eta_i}
            \right]
        \notag              \\
         & \qquad \plusleft
        \frac{e_i}{4}
        \left[
            \frac{H_{l,i}}{(H_{l,i}-e_i)^2}
            +\frac{H_{h,i}}{(H_{h,i}-e_i)^2}
            +\frac{F_{1l,i}+\ell_{l,i}}{(F_{1l,i}-\eta_i)^2}
            \right.
        \notag              \\
         & \contleft\left.
            \qquad\qquad\qquad\qquad\qquad\qquad +\frac{F_{1h,i}+\ell_{h,i}}{(F_{1h,i}-\eta_i)^2}
            \right]
        \notag              \\
         & \eqleft
        \frac{1}{4}
        \left[
        \frac{H_{l,i}(H_{l,i}-e_i)+e_iH_{l,i}}{(H_{l,i}-e_i)^2}
        \cbtightplus\frac{H_{h,i}(H_{h,i}-e_i)+e_iH_{h,i}}{(H_{h,i}-e_i)^2}
        \right]
        \notag              \\
         & \qquad \plusleft
        \frac{1}{4}
        \biggl[
            \frac{F_{1l,i}+\ell_{l,i}}{(F_{1l,i}-\eta_i)^2}
            \bigl(F_{1l,i}-\eta_i+e_i\bigr)
        \notag              \\
         & \hspace{6.7em}
            \qquad   +\frac{F_{1h,i}+\ell_{h,i}}{(F_{1h,i}-\eta_i)^2}
            \bigl(F_{1h,i}-\eta_i+e_i\bigr)
            \biggr]
        \notag              \\
         & \eqleft
        \frac{1}{4}
        \biggl[
            \frac{H_{l,i}^2}{(H_{l,i}-e_i)^2}
            \cbtightplus\frac{H_{h,i}^2}{(H_{h,i}-e_i)^2}
            \cbtightplus\frac{(F_{1l,i}+\ell_{l,i})(F_{1l,i}-\eta_{d,i})}{(F_{1l,i}-\eta_i)^2}
            \biggr.
        \notag              \\
         & \qquad\biggl.
            \qquad\qquad\qquad    +\frac{(F_{1h,i}+\ell_{h,i})(F_{1h,i}-\eta_{d,i})}{(F_{1h,i}-\eta_i)^2}
            \biggr].
        \label{eq:se_expanded_positive_form}
    \end{align}
    \endgroup
\end{samepage}
Under Assumption~1, this expression satisfies $s_{e,i}>0$ on any compact subset of the strict tracking-error and output corridor, and is locally uniformly bounded away from zero.  Indeed, inside the strict corridor,
\begin{equation}
    \left\{
    \begin{aligned}
         & \frac{H_{l,i}^2}{(H_{l,i}-e_i)^2}>0,          \\
         & \frac{H_{h,i}^2}{(H_{h,i}-e_i)^2}>0,          \\
         & (F_{1l,i}+\ell_{l,i})(F_{1l,i}-\eta_{d,i})>0, \\
         & (F_{1h,i}+\ell_{h,i})(F_{1h,i}-\eta_{d,i})>0.
    \end{aligned}
    \right.
    \label{eq:se_positive_factors}
\end{equation}
where the last two inequalities follow from $F_{1l,i}+\ell_{l,i}<0<F_{1h,i}+\ell_{h,i}$ and the strict reference margin in~\eqref{eq:reference_strict_feasibility}.  Hence
\begin{equation}
    \begin{aligned}
        s_{e,i}
         & =
        \frac{1}{4}
        \biggl[
            \frac{H_{l,i}^2}{(H_{l,i}-e_i)^2}
            +
        \frac{H_{h,i}^2}{(H_{h,i}-e_i)^2} \\
         & \qquad
            +
            \frac{(F_{1l,i}+\ell_{l,i})(F_{1l,i}-\eta_{d,i})}
        {(F_{1l,i}-\eta_i)^2}             \\
         & \qquad
            +
            \frac{(F_{1h,i}+\ell_{h,i})(F_{1h,i}-\eta_{d,i})}
            {(F_{1h,i}-\eta_i)^2}
            \biggr]>0 ,
    \end{aligned}
    \label{eq:se_strict_positivity_chain}
\end{equation}
and $s_{e,i}$ is locally uniformly positive on any compact subset of the strict tracking-error and output corridor.
The boundary-drift term is
\begin{equation}
    \begin{aligned}
        \vartheta_{e,i}
         & :={}
        e_i\frac{\partial\rho_i}{\partial t}=-\frac{e_i}{4}
        \bigg[
            \frac{e_i\dot H_{l,i}}{(H_{l,i}-e_i)^2}
        +\frac{e_i\dot H_{h,i}}{(H_{h,i}-e_i)^2} \\
         & \hspace{5.2em}
            +\frac{(\eta_i+\ell_{l,i})\dot F_{1l,i}}{(F_{1l,i}-\eta_i)^2}
            +\frac{(\eta_i+\ell_{h,i})\dot F_{1h,i}}{(F_{1h,i}-\eta_i)^2}
            \bigg].
    \end{aligned}
    \label{eq:ucbf_boundary_drift}
\end{equation}
Using $\dot\eta_i=\dot e_i+\dot\eta_{d,i}$ in~\eqref{eq:xie_chain_rule_grouped} gives
\begin{equation}
    \begin{aligned}
        \dot\xi_{e,i}
         & =
        \pi_{e,i}\dot e_i
        +\pi_{\eta,i}\dot\eta_i
        +\vartheta_{e,i} \\
         & =
        s_{e,i}e_{v,i}
        +\pi_{\eta,i}\dot\eta_{d,i}
        +\vartheta_{e,i}
    \end{aligned}
    \label{eq:xie_channel_differential}
\end{equation}
with $\bm S_e=\operatorname{diag}(s_{e,1},\ldots,s_{e,6})$ and $\bm q_e=[\pi_{\eta,1}\dot\eta_{d,1}+\vartheta_{e,1}, \ldots,\allowbreak \pi_{\eta,6}\dot\eta_{d,6}+\vartheta_{e,6}]^{\mathrm T}$, the stacked composite error-barrier dynamics are
\begin{equation}
    \dot{\bm\xi}_e
    =
    \bm S_e(t,\bm e,\bm\eta)\bm e_v
    +
    \bm q_e(t,\bm e,\bm\eta,\dot{\bm\eta}_d).
    \label{eq:ucbf_differential}
\end{equation}
On any compact subset of the strict tracking-error and output corridor, there exist finite constants $\underline s_e>0$, $\bar s_e>0$, and $\bar q_e>0$ such that
\begin{equation}
    0<\underline s_e\le\lambda_{\min}(\bm S_e)\le\|\bm S_e\|\le\bar s_e,
    \qquad
    \|\bm q_e\|\le\bar q_e .
    \label{eq:ucbf_local_bounds}
\end{equation}

The rate-barrier coordinate is differentiated analogously.  For the scalar coordinate
\begin{equation}
    \xi_{v,i}
    =
    \frac{F_{2l,i}F_{2h,i}\dot\eta_i}
    {(F_{2l,i}-\dot\eta_i)(F_{2h,i}-\dot\eta_i)},
    \label{eq:xiv_channel_definition_recalled}
\end{equation}
its total derivative is
\begin{equation}
    \dot\xi_{v,i}
    =
    \frac{\partial \xi_{v,i}}{\partial\dot\eta_i}\ddot\eta_i
    +
    \frac{\partial \xi_{v,i}}{\partial t}.
    \label{eq:xiv_chain_rule}
\end{equation}
with
\begin{subequations}
    \label{eq:ubf_partial_derivatives}
    \begingroup
    \setlength{\mathindent}{0pt}
    \begin{align}
        s_{v,i}
         & :={}
        \frac{\partial \xi_{v,i}}{\partial\dot\eta_i}
        =
        \frac{F_{2l,i}F_{2h,i}}
        {(F_{2l,i}-\dot\eta_i)^2(F_{2h,i}-\dot\eta_i)^2}
        \notag                      \\
         & \qquad\quad\times
        \biggl[
            (F_{2l,i}-\dot\eta_i)(F_{2h,i}-\dot\eta_i)
            +\dot\eta_i(F_{2h,i}-\dot\eta_i)
        \notag                      \\
         & \qquad\qquad\qquad\qquad
            +\dot\eta_i(F_{2l,i}-\dot\eta_i)
            \biggr]
        \notag                      \\
         & =
        \frac{F_{2l,i}F_{2h,i}}
        {(F_{2l,i}-\dot\eta_i)^2(F_{2h,i}-\dot\eta_i)^2}
        \notag                      \\
         & \quad\times
        \biggl[
        F_{2l,i}F_{2h,i}
        -F_{2l,i}\dot\eta_i
        -F_{2h,i}\dot\eta_i
        +\dot\eta_i^2
        \notag                      \\
         & \qquad\qquad\qquad
        +F_{2h,i}\dot\eta_i
        -\dot\eta_i^2
        +F_{2l,i}\dot\eta_i
        -\dot\eta_i^2
        \biggr]
        \notag                      \\
         & =
        \frac{F_{2l,i}F_{2h,i}\bigl(F_{2l,i}F_{2h,i}-\dot\eta_i^2\bigr)}
        {(F_{2l,i}-\dot\eta_i)^2(F_{2h,i}-\dot\eta_i)^2}.
        \label{eq:svi_partial_derivative}
    \end{align}
    \begin{samepage}
        \begin{align}
            q_{v,i}
             & :={}
            \frac{\partial \xi_{v,i}}{\partial t}
            \notag    \\
             & =
            \frac{
            \dot F_{2l,i}F_{2h,i}\dot\eta_i
            +F_{2l,i}\dot F_{2h,i}\dot\eta_i}
            {(F_{2l,i}-\dot\eta_i)(F_{2h,i}-\dot\eta_i)}
            \notag    \\
             & \quad-
            \frac{
            F_{2l,i}F_{2h,i}\dot\eta_i
            \bigl[\dot F_{2l,i}(F_{2h,i}-\dot\eta_i)
                +\dot F_{2h,i}(F_{2l,i}-\dot\eta_i)\bigr]}
            {(F_{2l,i}-\dot\eta_i)^2(F_{2h,i}-\dot\eta_i)^2}
            \notag    \\
             & =
            -\frac{F_{2h,i}\dot F_{2l,i}\dot\eta_i^2}
            {(F_{2l,i}-\dot\eta_i)^2(F_{2h,i}-\dot\eta_i)}
            \notag    \\
             & \quad
            -\frac{F_{2l,i}\dot F_{2h,i}\dot\eta_i^2}
            {(F_{2l,i}-\dot\eta_i)(F_{2h,i}-\dot\eta_i)^2}.
            \label{eq:qvi_partial_derivative}
        \end{align}
    \end{samepage}
    \endgroup
\end{subequations}
Because $F_{2l,i}<0<F_{2h,i}$ and $F_{2l,i}<\dot\eta_i<F_{2h,i}$, the sign structure satisfies $F_{2l,i}F_{2h,i}<0$, $F_{2l,i}F_{2h,i}-\dot\eta_i^2<0$, and $(F_{2l,i}-\dot\eta_i)^2(F_{2h,i}-\dot\eta_i)^2>0$.  Therefore,
\begin{equation}
    s_{v,i}
    =
    \frac{F_{2l,i}F_{2h,i}\bigl(F_{2l,i}F_{2h,i}-\dot\eta_i^2\bigr)}
    {(F_{2l,i}-\dot\eta_i)^2(F_{2h,i}-\dot\eta_i)^2}
    >0
\end{equation}
inside the open rate corridor, and $s_{v,i}$ is locally uniformly positive on any compact subset of the rate corridor.  With $\bm S_v=\operatorname{diag}(s_{v,1},\ldots,s_{v,6})$ and $\bm q_v=[q_{v,1},\ldots,q_{v,6}]^{\mathrm T}$, the stacked rate-barrier dynamics are
\begin{equation}
    \dot{\bm\xi}_v
    =
    \bm S_v(t,\dot{\bm\eta})\ddot{\bm\eta}
    +
    \bm q_v(t,\dot{\bm\eta}).
    \label{eq:ubf_differential}
\end{equation}
On any compact subset of the rate corridor, there exist constants $\underline s_v>0$, $\bar s_v>0$, and $\bar q_v>0$ such that
\begin{equation}
    0<\underline s_v\le\lambda_{\min}(\bm S_v)\le\|\bm S_v\|\le\bar s_v,\quad
    \|\bm q_v\|\le\bar q_v .
    \label{eq:ubf_local_bounds}
\end{equation}
for any compact subset of the admissible rate corridor.

\subsection{Barrier-Compatible Inertial-Rate Command}
\label{subsec:ucbf_rate_command}

The first design layer assigns a virtual inertial-rate command by matching the composite error-barrier dynamics.  Choose the target transformed tracking-error dynamics as
\begin{equation}
    \dot{\bm\xi}_e^\star
    =
    -\bm K_e\bm\xi_e,
    \qquad
    \bm K_e=\bm K_e^{\mathrm T}>0 .
    \label{eq:desired_ucbf_dynamics}
\end{equation}
Combining~\eqref{eq:desired_ucbf_dynamics} with~\eqref{eq:ucbf_differential} yields the matching equation
\begin{equation}
    \bm S_e
    \left(
    \dot{\bm\eta}_0-
    \dot{\bm\eta}_d
    \right)
    +
    \bm q_e
    =
    -\bm K_e\bm\xi_e .
    \label{eq:ucbf_rate_matching_equation}
\end{equation}
Since \(\bm S_e>0\) in the strict constraint interior, the raw composite-barrier-compatible inertial-rate command is
\begin{equation}
    \dot{\bm\eta}_0
    =
    \dot{\bm\eta}_d
    -
    \bm S_e^{-1}
    \left(
    \bm K_e\bm\xi_e+
    \bm q_e
    \right).
    \label{eq:ucbf_unconstrained_rate_command}
\end{equation}
If $\dot{\bm\eta}=\dot{\bm\eta}_0$, then~\eqref{eq:ucbf_differential} reduces to $\dot{\bm\xi}_e=-\bm K_e\bm\xi_e$.  To keep the commanded rate strictly inside the rate-admissible set, introduce a smooth time-dependent uniform-interior projection
$\mathcal P_v:\mathcal I\times\mathbb R^6\to\mathbb R^6$
satisfying, componentwise,
\begin{equation}
    F_{2l,i}(t)+\delta_{v,i}
    \le
    \mathcal P_{v,i}(t,r_i)
    \le
    F_{2h,i}(t)-\delta_{v,i},
    \qquad
    \delta_{v,i}>0,
    \label{eq:rate_projection_property}
\end{equation}
where each projected interval is nonempty.  The projection is the identity on the corresponding compact interior interval and has bounded first partial derivatives on the compact sets considered in the analysis.

Let $\bm\Xi_v(t,\cdot)$ denote the stacked rate-barrier transformation induced by~\eqref{eq:constraint_coordinate_xiv}.  Define the projected virtual rate as
\begin{equation}
    \bar{\bm v}_0(t)
    =
    \mathcal P_v\bigl(t,\dot{\bm\eta}_0(t)\bigr),
    \label{eq:projected_virtual_rate}
\end{equation}
and map it to the rate-barrier coordinate as
\begin{equation}
    \bm\xi_{v,0}
    =
    \bm\Xi_v\bigl(t,\bar{\bm v}_0(t)\bigr).
    \label{eq:projected_rate_barrier_command}
\end{equation}
Its time derivative is
\begin{equation}
    \begin{aligned}
        \dot{\bm\xi}_{v,0}
         & =
        \frac{\partial\bm\Xi_v}{\partial t}
        \bigl(t,\bar{\bm v}_0(t)\bigr)
        +
        \bm S_{v,0}(t)\dot{\bar{\bm v}}_0(t), \\
        \dot{\bar{\bm v}}_0(t)
         & =
        \frac{\partial\mathcal P_v}{\partial t}
        \bigl(t,\dot{\bm\eta}_0(t)\bigr)
        +
        \frac{\partial\mathcal P_v}{\partial\bm r}
        \bigl(t,\dot{\bm\eta}_0(t)\bigr)
        \ddot{\bm\eta}_0(t),
    \end{aligned}
    \label{eq:xi_v0_derivative}
\end{equation}
where $\bm S_{v,0}(t):=\frac{\partial\bm\Xi_v}{\partial\dot{\bm\eta}}\bigl(t,\bar{\bm v}_0(t)\bigr)$.  When the projection is inactive, $\bar{\bm v}_0=\dot{\bm\eta}_0$ and $\dot{\bar{\bm v}}_0=\ddot{\bm\eta}_0$. The command filter is imposed in the transformed rate-barrier coordinate:
\begin{equation}
    \left\{
    \begin{aligned}
        \dot{\bm\xi}_{v,c}
         & =
        \dot{\bm\xi}_{v,0}
        -
        \bm K_c\bm y_c, \\
        \bm y_c
         & =
        \bm\xi_{v,c}-\bm\xi_{v,0},
    \end{aligned}
    \right.
    \label{eq:corridor_command_filter}
\end{equation}
where \(\bm K_c=\bm K_c^{\mathrm T}>0\).  The associated admissible inertial-rate command can be recovered as
\begin{equation}
    \dot{\bm\eta}_c
    =
    \bm\Xi_v^{-1}(t,\bm\xi_{v,c}).
    \label{eq:inverse_ubf_command}
\end{equation}
Since each scalar rate-barrier map is strictly monotone from \((F_{2l,i},F_{2h,i})\) to \(\mathbb R\), the inverse map returns a rate in the strict admissible interval.  The filter-error dynamics are
\begin{equation}
    \dot{\bm y}_c
    =
    -\bm K_c\bm y_c .
    \label{eq:filter_error_dynamics}
\end{equation}

Define the transformed rate-loop error
\begin{equation}
    \bm z
    =
    \bm\xi_v-
    \bm\xi_{v,c} .
    \label{eq:transformed_rate_error}
\end{equation}
For each channel, the mean-value theorem applied to the scalar rate-barrier map gives
\begin{equation}
    \left\{
    \begin{aligned}
        \dot\eta_i-
        \mathcal P_{v,i}(t,\dot\eta_{0,i})
         & =
        \lambda_{v,i}(t)
        \left(z_i+y_{c,i}\right), \\
        \lambda_{v,i}(t)
         & =
        \left[
            \frac{\partial\Xi_{v,i}}{\partial\dot\eta_i}
            (t,\zeta_i)
            \right]^{-1}>0.
    \end{aligned}
    \right.
    \label{eq:scalar_mean_value_relation}
\end{equation}
where \(\zeta_i\) lies between \(\dot\eta_i\) and \(\mathcal P_{v,i}(t,\dot\eta_{0,i})\).  Equivalently,
\begin{equation}
    \left\{
    \begin{aligned}
        \dot{\bm\eta}-\mathcal P_v(t,\dot{\bm\eta}_0)
         & =
        \bm\Lambda_v(t)(\bm z+\bm y_c), \\
        \bm\Lambda_v(t)
         & =
        \operatorname{diag}(\lambda_{v,1},\ldots,\lambda_{v,6}),
        \qquad
        \lambda_{v,i}>0 .
    \end{aligned}
    \right.
    \label{eq:rate_mean_value_relation}
\end{equation}

When the projection is inactive, \(\mathcal P_v(t,\dot{\bm\eta}_0)=\dot{\bm\eta}_0\).  Substituting~\eqref{eq:ucbf_unconstrained_rate_command} and~\eqref{eq:rate_mean_value_relation} into~\eqref{eq:ucbf_differential} gives
\begin{equation}
    \begin{aligned}
        \dot{\bm\xi}_e
         & =
        \bm S_e
        \left(
        \dot{\bm\eta}_0-
        \dot{\bm\eta}_d
        \right)
        +
        \bm q_e
        +
        \bm S_e\bm\Lambda_v(\bm z+\bm y_c) \\
         & =
        -\bm K_e\bm\xi_e
        +
        \bm A_c(t)\bm z
        +
        \bm A_c(t)\bm y_c,
    \end{aligned}
    \label{eq:ucbf_error_dynamics}
\end{equation}
where $\bm A_c(t)=\bm S_e(t,\bm e,\bm\eta)\bm\Lambda_v(t)$.
For \(V_e=\bm\xi_e^{\mathrm T}\bm\xi_e/2\), this implies
\begin{equation}
    \dot V_e
    =
    -\bm\xi_e^{\mathrm T}\bm K_e\bm\xi_e
    +
    \bm\xi_e^{\mathrm T}\bm A_c\bm z
    +
    \bm\xi_e^{\mathrm T}\bm A_c\bm y_c.
    \label{eq:Ve_design_cross_term}
\end{equation}

% Revised subsection: Adaptive Robust DynamicInversion Acceleration Command
\subsection{Adaptive Robust Dynamic Inversion Acceleration Command}
\label{subsec:adaptive_robust_di_command}

The second design layer regulates the transformed rate-loop error through an inertial acceleration command.  Differentiating~\eqref{eq:transformed_rate_error} and using~\eqref{eq:ubf_differential} gives
\begin{equation}
    \dot{\bm z}
    =
    \dot{\bm\xi}_v-
    \dot{\bm\xi}_{v,c}
    =
    \bm S_v\ddot{\bm\eta}
    +
    \bm q_v
    -
    \dot{\bm\xi}_{v,c} .
    \label{eq:z_open_loop_transformed}
\end{equation}
Let $\bm a_c$ denote the commanded inertial acceleration before Newton--Euler inversion.  The disturbed realization is written as
\begin{equation}
    \ddot{\bm\eta}
    =
    \bm a_c+\bm d_\eta,
    \label{eq:acceleration_disturbed_realization}
\end{equation}
where $\bm d_\eta$ collects the inertial acceleration error induced by the lumped disturbance and imperfect aerodynamic cancellation.  Substituting~\eqref{eq:acceleration_disturbed_realization} into~\eqref{eq:z_open_loop_transformed} yields
\begin{equation}
    \left\{
    \begin{aligned}
        \dot{\bm z}
         & =
        \bm S_v\bm a_c
        +
        \bm q_v
        -
        \dot{\bm\xi}_{v,c}
        +
        \bm d_v, \\
        \bm d_v
         & =
        \bm S_v\bm d_\eta .
    \end{aligned}
    \right.
    \label{eq:z_open_loop_with_command}
\end{equation}

Since $\bm d_v=\bm S_v\bm R\bm M^{-1}\bm\Delta$, Assumption~3 gives $\|\bm\Delta(t)\|\le\bar\Delta$ for some unknown constant $\bar\Delta>0$.  Hence $\|\bm d_v\|\le\|\bm S_v\bm R\bm M^{-1}\|\,\|\bm\Delta\|\le\theta(1+\|\bm S_v\bm R\bm M^{-1}\|)$ for any unknown constant $\theta\ge\bar\Delta$.  Therefore, the transformed disturbance admits the bound
\begin{equation}
    \left\{
    \begin{aligned}
        \|\bm d_v\|
         & \le
        \theta\mu_v(t), \\
        \mu_v(t)
         & :={}
        1+
        \left\|
        \bm S_v(t,\dot{\bm\eta})\bm R(\bm\gamma)\bm M^{-1}
        \right\| .
    \end{aligned}
    \right.
    \label{eq:transformed_disturbance_assumption}
\end{equation}
for some unknown constant $\theta>0$.  Let $\hat\theta$ be its adaptive estimate and define the smooth robust compensator
\begin{equation}
    \bm r_\theta
    =
    \frac{\hat\theta^2\mu_v^2\bm z}
    {\sqrt{\hat\theta^2\mu_v^2\|\bm z\|^2+
            \epsilon_r^2(t)}} ,
    \label{eq:robust_vector_definition}
\end{equation}
where $\epsilon_r(t)>0$ is smooth and integrable.  Since $\hat\theta(t)\ge0$ under the adaptive law below, Lemma~\ref{lem:smooth_robust_residual} gives
\begin{equation}
    \hat\theta\mu_v\|\bm z\|
    -
    \bm z^{\mathrm T}\bm r_\theta
    \le
    \epsilon_r(t).
    \label{eq:smooth_robust_bound}
\end{equation}

The expected transformed rate-loop dynamics are assigned as
\begin{equation}
    \dot{\bm z}^{\star}
    =
    -\bm K_z\bm z
    -\bm A_c^{\mathrm T}\bm\xi_e
    -\bm r_\theta,
    \label{eq:desired_z_dynamics}
\end{equation}
where $\bm K_z=\bm K_z^{\mathrm T}>0$. The adaptive law is chosen as
\begin{equation}
    \dot{\hat\theta}
    =
    \Gamma_\theta\mu_v\|\bm z\|
    \label{eq:theta_adaptation}
\end{equation}
where $\Gamma_\theta>0$ and $\hat\theta(0)\ge0$. Solving the nominal matching equation between~\eqref{eq:z_open_loop_with_command} and~\eqref{eq:desired_z_dynamics} gives
\begin{equation}
    \bm a_c
    =
    \bm S_v^{-1}
    \left(
    \dot{\bm\xi}_{v,c}-\bm q_v+
    \dot{\bm z}^{\star}
    \right).
    \label{eq:matching_c}
\end{equation}
Substituting~\eqref{eq:desired_z_dynamics} into~\eqref{eq:matching_c} yields
\begin{equation}
    \begin{aligned}
        \bm a_c
        =
        \bm S_v^{-1}
        \bigl(
        \dot{\bm\xi}_{v,c}
        -\bm q_v
        -\bm K_z\bm z
        -\bm A_c^{\mathrm T}\bm\xi_e
        -\bm r_\theta
        \bigr).
    \end{aligned}
    \label{eq:ucbf_acceleration_command}
\end{equation}
Equivalently, the $i$th acceleration component is
\begin{equation}
    \begin{aligned}
        a_{c,i}
         & =
        \frac{1}{s_{v,i}}
        \bigl[
        \dot\xi_{v,c,i}
        -q_{v,i}
        -\left(\bm K_z\bm z\right)_i
        -\left(\bm A_c^{\mathrm T}\bm\xi_e\right)_i
        -r_{\theta,i}
        \bigr]                                     \\
         & =
        \frac{(F_{2l,i}-\dot\eta_i)^2(F_{2h,i}-\dot\eta_i)^2}
        {F_{2l,i}F_{2h,i}
        \bigl(F_{2l,i}F_{2h,i}-\dot\eta_i^2\bigr)} \\
         & \quad\times
        \bigl[
        \dot\xi_{v,c,i}
        -q_{v,i}
        -\left(\bm K_z\bm z\right)_i
        -\left(\bm A_c^{\mathrm T}\bm\xi_e\right)_i
        -r_{\theta,i}
        \bigr].
    \end{aligned}
    \label{eq:component_acceleration_command}
\end{equation}

Differentiating $\dot{\bm\eta}=\bm R(\bm\gamma)\bm\nu_B$ and substituting~\eqref{eq:dynamics_full} gives
\begin{equation}
    \ddot{\bm\eta}
    =
    \dot{\bm R}\bm\nu_B
    +
    \bm R\bm M^{-1}
    \left(
    \bm F_{\mathrm{GB}}
    +\bm F_{\mathrm{Aero}}
    +\bm\tau
    -\bm N
    +\bm\Delta
    \right).
    \label{eq:inertial_acceleration_airship}
\end{equation}

Solving~\eqref{eq:inertial_acceleration_airship} for $\bm\tau$ gives
\begin{equation}
    \begin{aligned}
        \bm\tau
        =
        \bm N
        -\bm F_{\mathrm{GB}}
        -\bm F_{\mathrm{Aero}}
        +
        \bm M\bm R^{-1}
        \left(
        \bm a_c-
        \dot{\bm R}\bm\nu_B
        \right).
    \end{aligned}
    \label{eq:di_step_c}
\end{equation}
With~\eqref{eq:di_step_c}, the disturbed acceleration realization becomes
\begin{equation}
    \left\{
    \begin{aligned}
        \ddot{\bm\eta}
         & =
        \bm a_c
        +
        \bm R\bm M^{-1}\bm\Delta, \\
        \bm d_v
         & =
        \bm S_v\bm R\bm M^{-1}\bm\Delta .
    \end{aligned}
    \right.
    \label{eq:ucbf_dynamic_inversion_input}
\end{equation}
Thus, uncertainty enters the transformed system through the rate-barrier dynamics, where it is weighted by the slope matrix $\bm S_v$ and the dynamic inversion map $\bm R\bm M^{-1}$.

\subsection{Transformed Closed-Loop System}
\label{subsec:closed_loop_transformed_system}

Substituting~\eqref{eq:ucbf_acceleration_command} into~\eqref{eq:z_open_loop_with_command} yields the equivalent unconstrained closed-loop system generated by the CBDI transformation
\begin{equation}
    \label{eq:closed_loop_transformed_system}
    \left\{
    \begin{aligned}
        \dot{\bm\xi}_e
         & =
        -\bm K_e\bm\xi_e
        +\bm A_c\bm z
        +\bm A_c\bm y_c, \\
        \dot{\bm y}_c
         & =
        -\bm K_c\bm y_c, \\
        \dot{\bm z}
         & =
        -\bm K_z\bm z
        -\bm A_c^{\mathrm T}\bm\xi_e
        -\bm r_\theta
        +\bm d_v .
    \end{aligned}
    \right.
\end{equation}

\begin{lemma}[Gain assignment for the transformed cascade]
    \label{prop:matrix_gain_assignment}
    Let $\bm\chi=[\bm\xi_e^{\mathrm T},\bm y_c^{\mathrm T},\bm z^{\mathrm T}]^{\mathrm T}$ and define
    \begin{equation}
        \bm Q_A(t)
        =
        \begin{bmatrix}
            \bm K_e                            & -\frac{1}{2}\bm A_c(t) & \bm0    \\
            -\frac{1}{2}\bm A_c^{\mathrm T}(t) & \bm K_c                & \bm0    \\
            \bm0                               & \bm0                   & \bm K_z
        \end{bmatrix}.
        \label{eq:interconnection_matrix}
    \end{equation}
    If there exist $c_e>0$, $c_c>0$, and $c_z>0$ such that
    \begin{equation}
        \bm Q_A(t)
        \ge
        \operatorname{diag}(c_e\bm I_6,c_c\bm I_6,c_z\bm I_6)
        \label{eq:matrix_gain_condition}
    \end{equation}
    on the closed-loop sublevel set, then the nominal part of~\eqref{eq:closed_loop_transformed_system} is dissipative in $\bm\chi$.
\end{lemma}

\begin{proof}
    Let $\bm E_e=\bm K_e-c_e\bm I_6$, $\bm E_c=\bm K_c-c_c\bm I_6$, and $\bm E_z=\bm K_z-c_z\bm I_6$.  The condition~\eqref{eq:matrix_gain_condition} is equivalent to $\bm E_z\ge0$ and
    \begin{equation}
        \begin{bmatrix}
            \bm E_e                         & -\frac{1}{2}\bm A_c \\
            -\frac{1}{2}\bm A_c^{\mathrm T} & \bm E_c
        \end{bmatrix}
        \ge0 .
        \label{eq:schur_block_condition}
    \end{equation}
    If $\bm E_e>0$, completing the square gives
    \begin{equation}
        \begin{aligned}
             &
            \begin{bmatrix}
                \bm\xi_e \\
                \bm y_c
            \end{bmatrix}^{\mathrm T}
            \begin{bmatrix}
                \bm E_e                         & -\frac{1}{2}\bm A_c \\
                -\frac{1}{2}\bm A_c^{\mathrm T} & \bm E_c
            \end{bmatrix}
            \begin{bmatrix}
                \bm\xi_e \\
                \bm y_c
            \end{bmatrix}                     \\
             & =
            \bm\xi_e^{\mathrm T}\bm E_e\bm\xi_e
            -\bm\xi_e^{\mathrm T}\bm A_c\bm y_c
            +\bm y_c^{\mathrm T}\bm E_c\bm y_c \\
             & =
            \left(
            \bm\xi_e-
            \frac{1}{2}\bm E_e^{-1}\bm A_c\bm y_c
            \right)^{\mathrm T}
            \bm E_e
            \left(
            \bm\xi_e-
            \frac{1}{2}\bm E_e^{-1}\bm A_c\bm y_c
            \right)                            \\
             & \quad+
            \bm y_c^{\mathrm T}
            \left(
            \bm E_c-
            \frac{1}{4}\bm A_c^{\mathrm T}\bm E_e^{-1}\bm A_c
            \right)
            \bm y_c .
        \end{aligned}
        \label{eq:schur_completion_expanded}
    \end{equation}
    Therefore~\eqref{eq:schur_block_condition} is guaranteed by
    \begin{subequations}
        \label{eq:schur_gain_condition}
        \begin{align}
            \bm K_z-c_z\bm I_6 & >0,\label{eq:schur_gain_z} \\
            \bm K_e-c_e\bm I_6 & >0,\label{eq:schur_gain_e} \\
            \bm K_c-c_c\bm I_6
                               & -
            \frac{1}{4}
            \bm A_c^{\mathrm T}
            (\bm K_e-c_e\bm I_6)^{-1}
            \bm A_c
            \ge0 .
            \label{eq:schur_gain_c}
        \end{align}
    \end{subequations}
    If $\|\bm A_c(t)\|\le\bar a_c$ on the considered sublevel set, then
    \begin{equation}
        \begin{aligned}
             & \bm y_c^{\mathrm T}
            \left(
            \bm K_c-c_c\bm I_6
            -
            \frac{1}{4}
            \bm A_c^{\mathrm T}
            (\bm K_e-c_e\bm I_6)^{-1}
            \bm A_c
            \right)
            \bm y_c                \\
             & \ge
            \left[
                \lambda_{\min}(\bm K_c)-c_c
                -
                \frac{\|\bm A_c(t)\|^2}
                {4(\lambda_{\min}(\bm K_e)-c_e)}
            \right]\|\bm y_c\|^2   \\
             & \ge
            \left[
                \lambda_{\min}(\bm K_c)-c_c
                -
                \frac{\bar a_c^2}
                {4(\lambda_{\min}(\bm K_e)-c_e)}
                \right]\|\bm y_c\|^2 .
        \end{aligned}
        \label{eq:scalar_schur_expanded}
    \end{equation}
    Hence a scalar sufficient condition is
    \begin{equation}
        \begin{aligned}
            \lambda_{\min}(\bm K_z) & >c_z, \\
            \lambda_{\min}(\bm K_e) & >c_e, \\
            \lambda_{\min}(\bm K_c) & >
            c_c+
            \frac{\bar a_c^2}{4(\lambda_{\min}(\bm K_e)-c_e)} .
        \end{aligned}
        \label{eq:scalar_sufficient_gain_condition}
    \end{equation}
    The quadratic form associated with $\bm Q_A(t)$ is therefore bounded below by $c_e\|\bm\xi_e\|^2+c_c\|\bm y_c\|^2+c_z\|\bm z\|^2$, which proves the claim.
\end{proof}

Lemma~\ref{prop:matrix_gain_assignment} isolates the gain margin required to dominate the barrier-induced interconnection $\bm A_c=\bm S_e\bm\Lambda_v$.  On compact subsets of the constraint interior, boundedness of $\bm A_c$ makes the condition satisfiable by choosing $\bm K_c$ sufficiently large.

\subsection{Stability and Forward-Invariance Analysis}
\label{subsec:stability_constraint_preservation}

\begin{theorem}[Robust CBDI with inactive rate projection]
    \label{thm:ucbf_dynamic_inversion}
    Suppose Assumptions~1--3 hold and the initial airship state lies in the strict constraint interior.  Let the time-dependent rate projection \(\mathcal P_v(t,\cdot)\) be uniformly interior as in~\eqref{eq:rate_projection_property}.  Consider the exact-matching case in which the raw composite-barrier-compatible rate command~\eqref{eq:ucbf_unconstrained_rate_command} remains in the identity region of \(\mathcal P_v(t,\cdot)\) along the closed-loop trajectory, so that
    \begin{equation}
        \mathcal P_v\bigl(t,\dot{\bm\eta}_0(t)\bigr)
        =
        \dot{\bm\eta}_0(t),
        \qquad t\ge0 .
        \label{eq:inactive_projection_condition_theorem}
    \end{equation}
    If the gains satisfy Lemma~\ref{prop:matrix_gain_assignment}, then for any \(\Gamma_\theta>0\), \(\hat\theta(0)\ge0\), and any positive \(\epsilon_r\in L_1[0,\infty)\), the input~\eqref{eq:di_step_c} with~\eqref{eq:ucbf_acceleration_command} and~\eqref{eq:theta_adaptation} renders \(\bm\xi_e\), \(\bm y_c\), \(\bm z\), \(\bm\xi_v\), \(\hat\theta\), \(\bm a_c\), and \(\bm\tau\) bounded.  Consequently, the tracking-error, output, and actual rate constraints in~\eqref{eq:combined_constraints} are forward invariant for the resulting closed-loop trajectory.  Moreover, \(\bm\xi_e,\bm y_c,\bm z\in L_2[0,\infty)\) and \(\dot{\bm\xi}_e,\dot{\bm y}_c,\dot{\bm z}\in L_\infty[0,\infty)\). Hence \(\bm\xi_e(t)\to\bm0\), \(\bm y_c(t)\to\bm0\), and \(\bm z(t)\to\bm0\). The tracking control error satisfies \(\bm e(t)\to\bm0\).
\end{theorem}

\begin{remark}
    The inactive-projection condition in~\eqref{eq:inactive_projection_condition_theorem} is a standard feasibility condition for the exact-matching analysis.  When the raw rate command approaches the admissible-rate boundary, the projection \(\mathcal P_v(t,\cdot)\) acts as an implementation safeguard that keeps the commanded rate strictly inside the prescribed rate corridor, but the equality-based cancellation used in~\eqref{eq:ucbf_error_dynamics} is then replaced by a projection residual.
\end{remark}

\begin{proof}
    The proof proceeds on the maximal interval on which the solution remains in the strict constraint interior and then excludes finite boundary escape by the singularity of the barrier coordinates.

    \emph{Closed-loop transformed dynamics.}
    Let $[0,T_{\max})$ be the maximal interval on which the solution remains inside the strict constraint interior.  On this interval all composite error-barrier and rate-barrier maps are well defined.  Let $\tilde\theta=\theta-\hat\theta$ and choose Lyapunov function candidate as
    \begin{equation}
        V
        =
        \frac{1}{2}\bm\xi_e^{\mathrm T}\bm\xi_e
        +
        \frac{1}{2}\bm y_c^{\mathrm T}\bm y_c
        +
        \frac{1}{2}\bm z^{\mathrm T}\bm z
        +
        \frac{1}{2\Gamma_\theta}\tilde\theta^2 .
        \label{eq:ucbf_lyapunov}
    \end{equation}
    Substituting~\eqref{eq:ucbf_acceleration_command} into~\eqref{eq:z_open_loop_with_command} gives
    \begin{equation}
        \dot{\bm z}
        =
        -\bm K_z\bm z
        -\bm A_c^{\mathrm T}\bm\xi_e
        -\bm r_\theta
        +\bm d_v .
        \label{eq:z_matching_residual_expanded}
    \end{equation}
    Together with~\eqref{eq:ucbf_error_dynamics} and~\eqref{eq:filter_error_dynamics}, this yields the closed-loop transformed system~\eqref{eq:closed_loop_transformed_system}.

    \emph{Lyapunov estimate.}
    Differentiating~\eqref{eq:ucbf_lyapunov} along~\eqref{eq:closed_loop_transformed_system} gives
    \begin{equation}
        \begin{aligned}
            \dot V
            = &
            \bm\xi_e^{\mathrm T}\dot{\bm\xi}_e
            +\bm y_c^{\mathrm T}\dot{\bm y}_c
            +\bm z^{\mathrm T}\dot{\bm z}
            +\frac{1}{\Gamma_\theta}\tilde\theta\dot{\tilde\theta} \\
            = &
            \bm\xi_e^{\mathrm T}
            \bigl(-\bm K_e\bm\xi_e+\bm A_c\bm z+\bm A_c\bm y_c\bigr)
            -\bm y_c^{\mathrm T}\bm K_c\bm y_c                     \\
              & +
            \bm z^{\mathrm T}
            \bigl(-\bm K_z\bm z-\bm A_c^{\mathrm T}\bm\xi_e-\bm r_\theta+\bm d_v\bigr)
            -\frac{1}{\Gamma_\theta}\tilde\theta\dot{\hat\theta}   \\
            = &
            -\bm\xi_e^{\mathrm T}\bm K_e\bm\xi_e
            -\bm y_c^{\mathrm T}\bm K_c\bm y_c
            -\bm z^{\mathrm T}\bm K_z\bm z                         \\
              & +
            \bm\xi_e^{\mathrm T}\bm A_c\bm z
            -\bm z^{\mathrm T}\bm A_c^{\mathrm T}\bm\xi_e
            +\bm\xi_e^{\mathrm T}\bm A_c\bm y_c                    \\
              & -
            \bm z^{\mathrm T}\bm r_\theta
            +\bm z^{\mathrm T}\bm d_v
            -\frac{1}{\Gamma_\theta}\tilde\theta\dot{\hat\theta}   \\
            = &
            -\bm\xi_e^{\mathrm T}\bm K_e\bm\xi_e
            -\bm y_c^{\mathrm T}\bm K_c\bm y_c
            -\bm z^{\mathrm T}\bm K_z\bm z
            +\bm\xi_e^{\mathrm T}\bm A_c\bm y_c                    \\
              & -
            \bm z^{\mathrm T}\bm r_\theta
            +\bm z^{\mathrm T}\bm d_v
            -\frac{1}{\Gamma_\theta}\tilde\theta\dot{\hat\theta},
        \end{aligned}
        \label{eq:chi_vdot_raw}
    \end{equation}

    By Lemma~\ref{prop:matrix_gain_assignment}, the nominal quadratic terms in~\eqref{eq:chi_vdot_raw} are bounded above by $-c_e\|\bm\xi_e\|^2-c_c\|\bm y_c\|^2-c_z\|\bm z\|^2$.
    Combining this bound with~\eqref{eq:chi_vdot_raw} yields
    \begin{equation}
        \begin{aligned}
            \dot V
            \le
             & -c_e\|\bm\xi_e\|^2
            -c_c\|\bm y_c\|^2
            -c_z\|\bm z\|^2
            -\bm z^{\mathrm T}\bm r_\theta \\
             & +
            \bm z^{\mathrm T}\bm d_v
            -
            \frac{1}{\Gamma_\theta}\tilde\theta\dot{\hat\theta} .
        \end{aligned}
        \label{eq:vdot_matrix_stage}
    \end{equation}

    \emph{Robust-adaptive residual estimate.}
    By Assumption~3 and $\mu_v$ in~\eqref{eq:transformed_disturbance_assumption}, there exists an unknown constant $\theta>0$ such that $\|\bm d_v(t)\|\le\theta\mu_v(t)$ for all $t\ge0$.
    Using the Cauchy--Schwarz inequality~\cite{steele2004cauchy} and the decomposition $\theta=\hat\theta+\tilde\theta$, one obtains
    \begin{equation}
        \begin{aligned}
            \bm z^{\mathrm T}\bm d_v
             & \le
            \|\bm z\|\,\|\bm d_v\|                  \\
             & \le
            \theta\mu_v\|\bm z\|                    \\
             & =
            (\hat\theta+\tilde\theta)\mu_v\|\bm z\| \\
             & =
            \hat\theta\mu_v\|\bm z\|
            +
            \tilde\theta\mu_v\|\bm z\| .
        \end{aligned}
        \label{eq:adaptive_disturbance_split}
    \end{equation}
    Since $\hat\theta(0)\ge0$ and $\dot{\hat\theta}=\Gamma_\theta\mu_v\|\bm z\|\ge0$, one has $\hat\theta(t)\ge0$.  Applying Lemma~\ref{lem:smooth_robust_residual} with $a=\hat\theta\mu_v\|\bm z\|$ and $b=\epsilon_r(t)$ gives
    \begin{equation}
        \begin{aligned}
            0
             & \le
            \hat\theta\mu_v\|\bm z\|
            -
            \frac{\hat\theta^2\mu_v^2\|\bm z\|^2}
            {\sqrt{\hat\theta^2\mu_v^2\|\bm z\|^2+\epsilon_r^2(t)}} \\
             & =
            \hat\theta\mu_v\|\bm z\|
            -
            \bm z^{\mathrm T}\bm r_\theta
            \le
            \epsilon_r(t).
        \end{aligned}
        \label{eq:smooth_robust_bound_expanded}
    \end{equation}
    Substituting~\eqref{eq:adaptive_disturbance_split} into~\eqref{eq:vdot_matrix_stage} gives
    \begin{equation}
        \begin{aligned}
            \dot V
            \le
             & -c_e\|\bm\xi_e\|^2
            -c_c\|\bm y_c\|^2
            -c_z\|\bm z\|^2            \\
             & -
            \bm z^{\mathrm T}\bm r_\theta
            +
            \hat\theta\mu_v\|\bm z\|
            +
            \tilde\theta\mu_v\|\bm z\| \\
             & -
            \frac{1}{\Gamma_\theta}\tilde\theta\dot{\hat\theta}.
        \end{aligned}
        \label{eq:vdot_after_disturbance_split}
    \end{equation}
    Applying~\eqref{eq:smooth_robust_bound_expanded} to~\eqref{eq:vdot_after_disturbance_split} yields
    \begin{equation}
        \begin{aligned}
            \dot V
            \le
             & -c_e\|\bm\xi_e\|^2
            -c_c\|\bm y_c\|^2
            -c_z\|\bm z\|^2       \\
             & +
            \tilde\theta\mu_v\|\bm z\|
            -
            \frac{1}{\Gamma_\theta}\tilde\theta\dot{\hat\theta}
            +
            \epsilon_r(t).
        \end{aligned}
        \label{eq:vdot_before_adaptive_cancellation}
    \end{equation}
    Substituting the adaptive law~\eqref{eq:theta_adaptation} into the parameter-error term gives
    \begin{equation}
        \begin{aligned}
            \tilde\theta\mu_v\|\bm z\|
            -
            \frac{1}{\Gamma_\theta}\tilde\theta\dot{\hat\theta}
             & =
            \tilde\theta\mu_v\|\bm z\|
            -
            \frac{1}{\Gamma_\theta}\tilde\theta
            \bigl(\Gamma_\theta\mu_v\|\bm z\|\bigr) \\
             & =
            \tilde\theta\mu_v\|\bm z\|-
            \tilde\theta\mu_v\|\bm z\|=0 .
        \end{aligned}
        \label{eq:adaptive_cancellation_expanded}
    \end{equation}
    Thus
    \begin{equation}
        \dot V
        \le
        -c_e\|\bm\xi_e\|^2
        -c_c\|\bm y_c\|^2
        -c_z\|\bm z\|^2
        +\epsilon_r(t).
        \label{eq:ucbf_vdot_final}
    \end{equation}

    \emph{A priori bounds and constraint invariance.}
    Integrating~\eqref{eq:ucbf_vdot_final} over any $[0,t]\subset[0,T_{\max})$ gives
    \begin{equation}
        \begin{aligned}
            V(t)
             & +c_e\int_0^t\|\bm\xi_e(s)\|^2\,ds + c_c\int_0^t\|\bm y_c(s)\|^2\,ds \\
             & +c_z\int_0^t\|\bm z(s)\|^2\,ds \quad\le
            V(0)+\int_0^t\epsilon_r(s)\,ds .
        \end{aligned}
        \label{eq:integrated_vdot_rearranged}
    \end{equation}
    Since $\epsilon_r\in L_1[0,\infty)$, define $\bar\epsilon_r:=\int_0^\infty\epsilon_r(s)\,ds <\infty$.  Then~\eqref{eq:integrated_vdot_rearranged} implies the following uniform energy estimate, valid for all $t\in[0,T_{\max})$:
    \begin{equation}
        \begin{aligned}
            V(t) & +c_e\int_0^t\|\bm\xi_e(s)\|^2\,ds
            +c_c\int_0^t\|\bm y_c(s)\|^2\,ds         \\
                 & +c_z\int_0^t\|\bm z(s)\|^2\,ds
            \le V(0)+\bar\epsilon_r.
        \end{aligned}
        \label{eq:ucbf_integral_bound}
    \end{equation}
    From the positive definiteness of~\eqref{eq:ucbf_lyapunov} and the uniform estimate~\eqref{eq:ucbf_integral_bound}, one obtains \(\bm\xi_e,\bm y_c,\bm z,\tilde\theta\in L_\infty[0,T_{\max})\) and \(\bm\xi_e,\bm y_c,\bm z\in L_2[0,T_{\max})\).  Since \(\theta\) is constant and \(\tilde\theta=\theta-\hat\theta\), it also follows that \(\hat\theta\in L_\infty[0,T_{\max})\).  It remains to bound the rate-barrier coordinate.  From \(\bm z=\bm\xi_v-\bm\xi_{v,c}\) and \(\bm y_c=\bm\xi_{v,c}-\bm\xi_{v,0}\), one obtains
    \begin{equation}
        \bm\xi_v
        =
        \bm z+\bm y_c+\bm\xi_{v,0} .
        \label{eq:xi_v_decomposition}
    \end{equation}
    The projection property~\eqref{eq:rate_projection_property} gives, for each channel,
    \begin{equation}
        F_{2l,i}(t)+\delta_{v,i}
        \le
        \mathcal P_{v,i}(t,\dot\eta_{0,i})
        \le
        F_{2h,i}(t)-\delta_{v,i} .
        \label{eq:projected_rate_margin_recalled}
    \end{equation}
    \noindent
    By~\eqref{eq:projected_rate_margin_recalled} and~\eqref{eq:constraint_coordinate_xiv}, $\bm\xi_{v,0}$ is uniformly bounded; that is, $\|\bm\xi_{v,0}(t)\|\le\bar\xi_{v,0}$ for some $\bar\xi_{v,0}>0$.  Then~\eqref{eq:xi_v_decomposition} gives
    \begin{equation}
        \begin{aligned}
            \|\bm\xi_v(t)\|
             & \le
            \|\bm z(t)\|+
            \|\bm y_c(t)\|+
            \|\bm\xi_{v,0}(t)\| \\
             & \le
            2\sqrt{2\bigl(V(0)+\bar\epsilon_r\bigr)}
            +\bar\xi_{v,0}.
        \end{aligned}
        \label{eq:xi_v_final_uniform_bound}
    \end{equation}
    Hence $\bm\xi_v\in L_\infty[0,T_{\max})$.

    \emph{Boundedness of the acceleration and force/moment commands.}
    Bounded \(\bm\xi_e\) and \(\bm\xi_v\) exclude boundary approach, so the closed-loop trajectory remains in a compact subset of the strict admissible corridors. Hence \(\bm\eta\), \(\dot{\bm\eta}\), and \(\bm\nu_B=\bm R^{-1}\dot{\bm\eta}\) are bounded. Smoothness on this compact set gives bounded \(\bm S_e\), \(\bm S_e^{-1}\), \(\bm q_e\), \(\bm S_v\), \(\bm S_v^{-1}\), \(\bm q_v\), \(\bm\Lambda_v\), and therefore bounded \(\bm A_c=\bm S_e\bm\Lambda_v\).

    Since $\dot{\bm\eta}_d$, $\bm S_e^{-1}$, $\bm\xi_e$, and $\bm q_e$ are bounded, so is $\dot{\bm\eta}_0$ in~\eqref{eq:ucbf_unconstrained_rate_command}.  Differentiating it gives
    \begin{equation}
        \begin{aligned}
            \ddot{\bm\eta}_0
             & =
            \ddot{\bm\eta}_d
            -
            \dot{\bm S}_e^{-1}
            \left(
            \bm K_e\bm\xi_e+\bm q_e
            \right)
            -
            \bm S_e^{-1}
            \left(
            \bm K_e\dot{\bm\xi}_e+\dot{\bm q}_e
            \right), \\
            \dot{\bm S}_e^{-1}
             & =
            -\bm S_e^{-1}\dot{\bm S}_e\bm S_e^{-1}.
        \end{aligned}
        \label{eq:eta0_second_derivative_expanded}
    \end{equation}
    On the compact closed-loop set, Assumptions~2--3 and the bounds above imply $\dot{\bm S}_e,\dot{\bm q}_e\in L_\infty[0,T_{\max})$.  Together with~\eqref{eq:ucbf_error_dynamics}, this gives $\dot{\bm\xi}_e,\ddot{\bm\eta}_0\in L_\infty[0,T_{\max})$.  Since $\mathcal P_v$ has bounded first partial derivatives,~\eqref{eq:xi_v0_derivative} yields $\dot{\bar{\bm v}}_0,\dot{\bm\xi}_{v,0}\in L_\infty[0,T_{\max})$; hence $\dot{\bm\xi}_{v,c}\in L_\infty[0,T_{\max})$.  The robust term is also bounded because $\|\bm r_\theta\|\le\hat\theta\mu_v$ and both factors are bounded.  Thus~\eqref{eq:ucbf_acceleration_command} gives $\bm a_c\in L_\infty[0,T_{\max})$, and~\eqref{eq:di_step_c} gives $\bm\tau\in L_\infty[0,T_{\max})$.

    For forward invariance, suppose by contradiction that $T_{\max}<\infty$.  Then some boundary distance vanishes along a sequence $t_k\uparrow T_{\max}$, so for some channel $i$:
    \begin{subequations}
        \label{eq:boundary_escape_alternatives}
        \begin{align}
             & e_i(t_k)\to H_{l,i}(t_k)
            \quad\text{or}\quad
            e_i(t_k)\to H_{h,i}(t_k),
            \label{eq:boundary_escape_tracking} \\
             & \eta_i(t_k)\to F_{1l,i}(t_k)
            \quad\text{or}\quad
            \eta_i(t_k)\to F_{1h,i}(t_k),
            \label{eq:boundary_escape_output}   \\
             & \dot\eta_i(t_k)\to F_{2l,i}(t_k)
            \quad\text{or}\quad
            \dot\eta_i(t_k)\to F_{2h,i}(t_k).
            \label{eq:boundary_escape_rate}
        \end{align}
    \end{subequations}
    The tracking-error and output alternatives imply $|\xi_{e,i}(t_k)|\to\infty$ by~\eqref{eq:constraint_coordinate_blowup_xie} and~\eqref{eq:output_boundary_error_separation}, while the rate alternative implies $|\xi_{v,i}(t_k)|\to\infty$ by~\eqref{eq:constraint_coordinate_blowup_xiv}.  These conclusions contradict the boundedness of $\bm\xi_e$ and $\bm\xi_v$.  Hence $T_{\max}=\infty$, and the constraints in~\eqref{eq:combined_constraints} are forward invariant.

    \emph{Uniform continuity of the transformed states.}
    Forward invariance extends the compact-interior bounds to $[0,\infty)$.  Equations~\eqref{eq:ucbf_error_dynamics},~\eqref{eq:filter_error_dynamics}, and~\eqref{eq:z_matching_residual_expanded}, together with bounded $\bm A_c$, $\bm r_\theta$, and $\bm d_v$, give $\dot{\bm\xi}_e,\dot{\bm y}_c,\dot{\bm z}\in L_\infty[0,\infty)$.  Hence $\bm\xi_e$, $\bm y_c$, and $\bm z$ are uniformly continuous.

    \emph{Convergence.}
    Since $\bm\xi_e,\bm y_c,\bm z\in L_2[0,\infty)$ and their derivatives are bounded, Barbalat's lemma gives $\bm\xi_e(t)\to\bm0$, $\bm y_c(t)\to\bm0$, and $\bm z(t)\to\bm0$ as $t\to\infty$. To recover physical-error convergence, it is enough to lower-bound the scaling $\rho_i$.  For $e_i\in(H_{l,i},H_{h,i})$, the two tracking-error terms in $\rho_i$ satisfy $\displaystyle \frac{H_{l,i}}{H_{l,i}-e_i}+\frac{H_{h,i}}{H_{h,i}-e_i}\ge1$. The output-envelope terms are positive in the strict admissible corridor. Since $\rho_i$ is one fourth of the sum of the four terms in~\eqref{eq:constraint_coordinate_rho}, $\rho_i(t,e_i(t),\eta_i(t))\ge1/4$. Therefore, from $\xi_{e,i}=\rho_i e_i$,
    \begin{equation}
        |e_i(t)|
        =
        \frac{|\xi_{e,i}(t)|}{\rho_i(t,e_i,\eta_i)}
        \le
        4|\xi_{e,i}(t)|
        \to0.
        \label{eq:physical_error_convergence}
    \end{equation}
    Hence $\bm e(t)\to\bm0$, which completes the proof.
\end{proof}

\section{Simulation Results and Analysis}\label{sec:sim}
\captionsetup[figure]{skip=2pt}

Numerical simulations are performed on the 6-DOF unmanned airship model to assess the proposed CBDI controller under simultaneous tracking-error, state, and rate constraints. The detailed airship parameters can be found in~\cite{liang2026adaptive}, and the initial offsets are listed in \tabref{tab:simulation_parameters}. All methods compared are evaluated under the same reference trajectory, disturbance input, and constraint schedule. The desired trajectory is prescribed as
\begin{equation*}
    \left\{
    \begin{aligned}
        x_d(t) & =2000\sin(0.005t)+2000\cos(0.0025t) \\
        y_d(t) & =2000\sin(0.0025t)+2000\cos(0.005t) \\
        z_d(t) & =19000+0.1t
    \end{aligned}
    \right.
\end{equation*}

\begin{center}
    \captionof{table}{Airship parameters and simulation initial settings.}
    \label{tab:simulation_parameters}
    \footnotesize
    \renewcommand{\arraystretch}{1.15}
    \setlength{\tabcolsep}{4pt}
    \resizebox{0.75\textwidth}{!}{%
        \begin{tabular}{lcc}
            \hline\hline
            \textbf{Parameter}            & \textbf{Symbol}   & \textbf{Value}                                   \\
            \hline
            Airship mass                  & $m$               & $9400\,\mathrm{kg}$                              \\
            Semi-major axis, front        & $a_1$             & $63.5\,\mathrm{m}$                               \\
            Semi-major axis, rear         & $a_2$             & $62.5\,\mathrm{m}$                               \\
            Semi-minor axis               & $b$               & $60.0\,\mathrm{m}$                               \\
            Axial moment of inertia       & $I_{xx}$          & $2.0\times10^4\,\mathrm{kg\,m^2}$                \\
            Transverse moments of inertia & $I_{yy},I_{zz}$   & $5.5\times10^4\,\mathrm{kg\,m^2}$                \\
            Initial position error        & $\bm e_p(0)$      & $[-80,-80,-80]^{\mathrm T}$ $\mathrm{m}$         \\
            Initial attitude error        & $\bm e_\gamma(0)$ & $[-0.25,-0.20,-0.60]^{\mathrm T}$ $\mathrm{rad}$ \\
            Initial adaptive estimate     & $\hat\theta(0)$   & $3$                                              \\
            \hline\hline
        \end{tabular}%
    }
\end{center}

In the simulation, the tracking-error bounds are assigned as a symmetric exponentially contracting envelope.  Specifically, $H_{h,i}(t)$ decreases from $H_{0,i}$ to $H_{\infty,i}$ with decay rate $\lambda_i=3/140$, and $H_{l,i}(t)=-H_{h,i}(t)$.  The initial width is $H_{0,i}=\max(1.35|e_i(0)|,H_{0,\min,i})$.  The terminal and minimum widths are $\bm H_\infty=[5,\allowbreak 5,\allowbreak 5,\allowbreak 0.03,\allowbreak 0.03,\allowbreak 0.05]^{\mathrm T}$ and $\bm H_{0,\min}=[80,\allowbreak 80,\allowbreak 80,\allowbreak 0.35,\allowbreak 0.35,\allowbreak 0.60]^{\mathrm T}$.  This choice is a numerical envelope for evaluating constraint preservation.

\begin{center}
    \centering
    \includegraphics[width=0.68\textwidth]{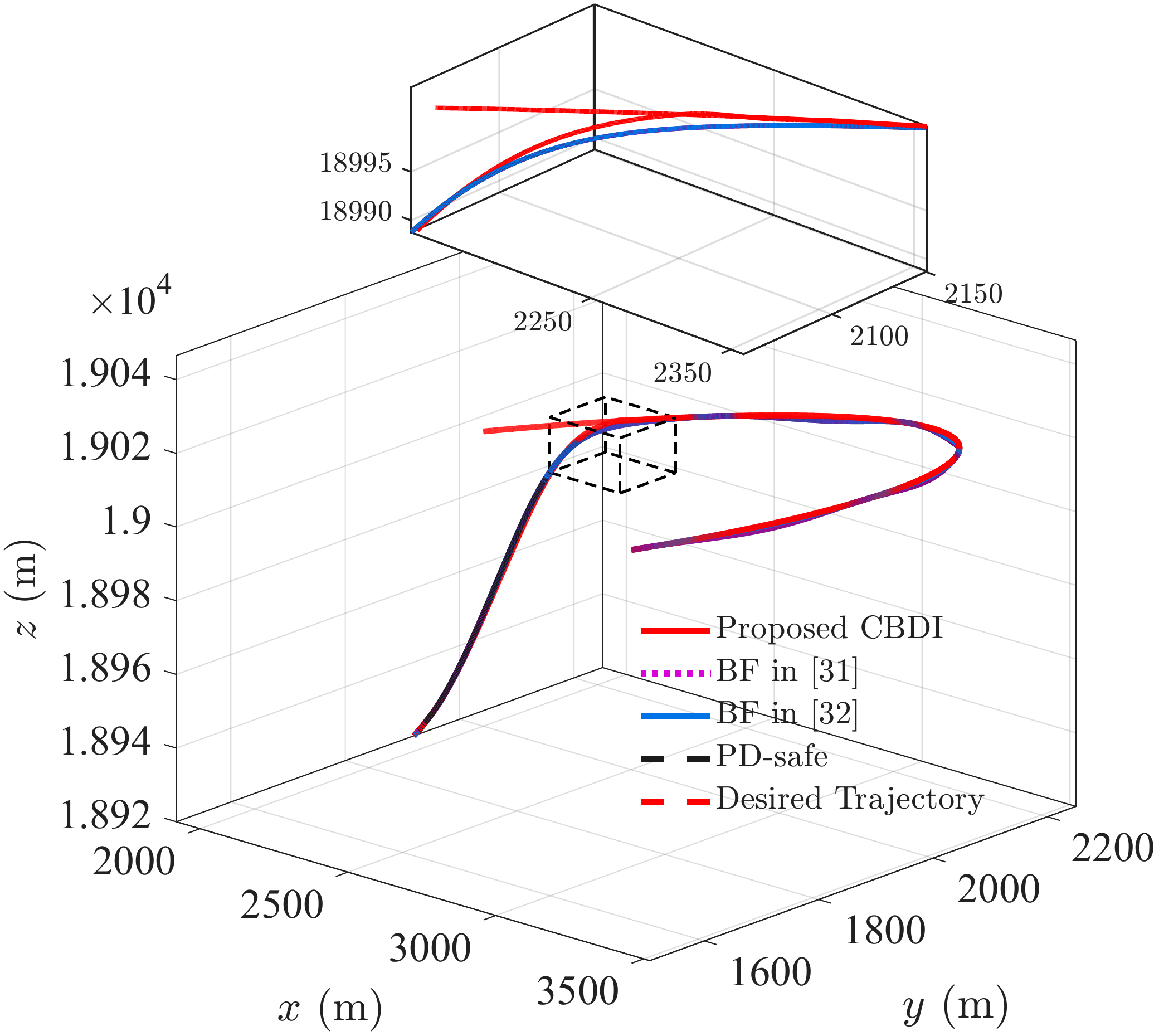}
    \captionof{figure}{Three-dimensional trajectory comparison under the proposed CBDI controller, the BF baseline in~\cite{zhao2020unified}, the BF baseline in~\cite{li2024composite}, and the PD-safe baseline.}
    \label{fig:sim_compare_trajectory_3d}
\end{center}

\figref{fig:sim_compare_trajectory_3d} presents the full three-dimensional trajectory comparison. All controllers are able to reproduce the prescribed helical motion and follow the varying altitude reference over the entire maneuver. The differences become evident in the enlarged view, where the transient response during the initial large-error phase is highlighted. The two barrier-function baselines isolate different components of the proposed framework. The method in Ref.~\cite{zhao2020unified} enforces output and state constraints using a unified barrier formulation, while Ref.~\cite{li2024composite} focuses on tracking-error constraints via a composite boundary construction. The PD-safe controller applies standard proportional-derivative acceleration within a dynamic inversion loop, augmented with safety braking but without barrier-coordinate correction. Compared with these baselines, the proposed CBDI maintains trajectories closer to the reference during the early recovery stage. This improvement is consistent with the barrier-coordinate modification of the acceleration command, which enhances transient behavior before the system enters steady tracking.

\begin{center}
    \centering
    \includegraphics[width=0.65\linewidth]{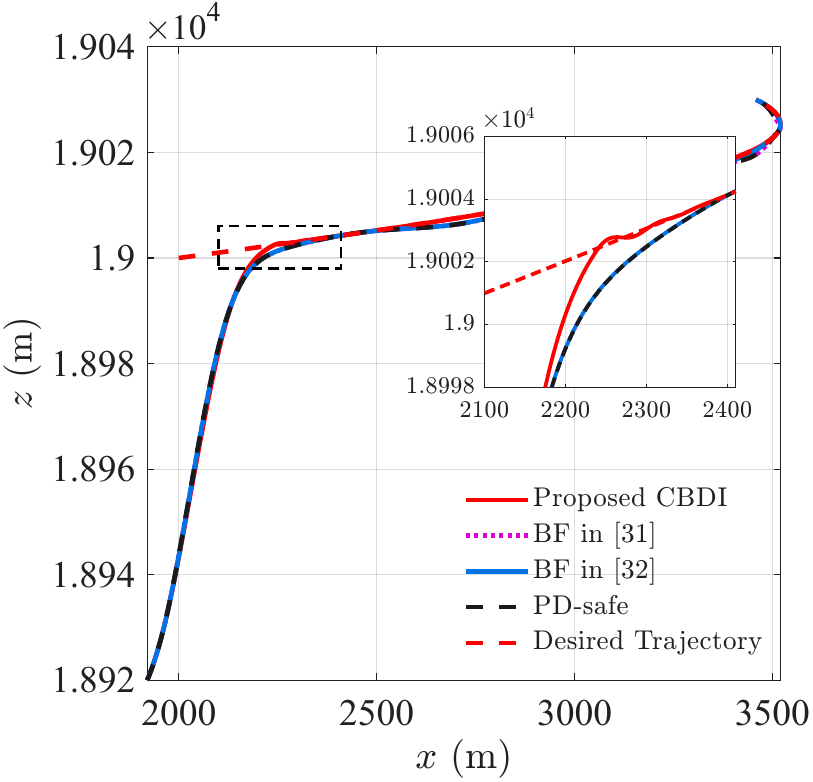}\\[-1mm]
    \includegraphics[width=0.65\linewidth]{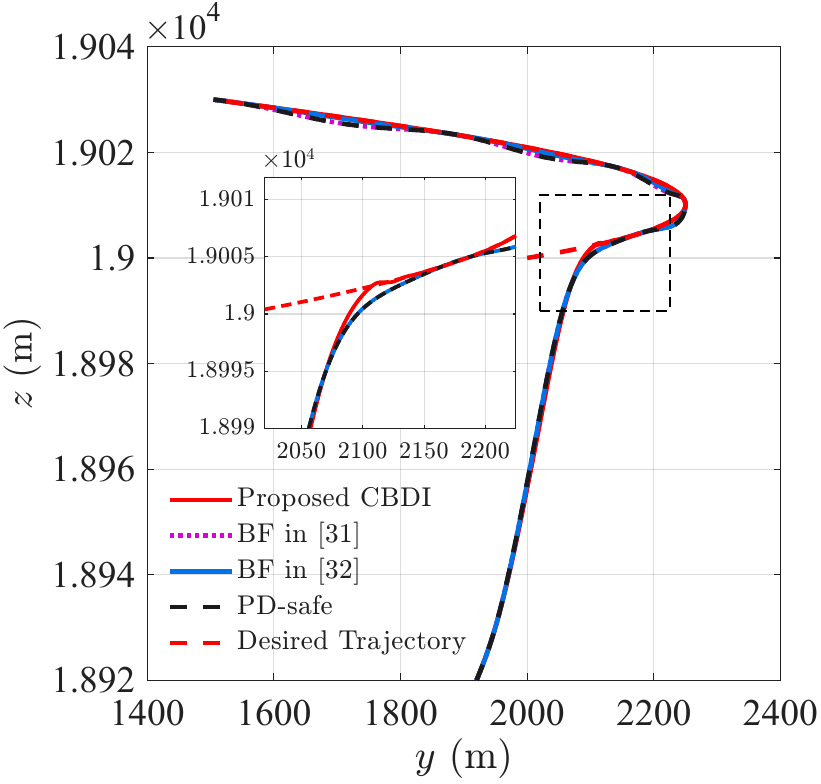}
    \captionof{figure}{Two-dimensional projections of the trajectory comparison in the vertical $(x,z)$ and $(y,z)$ planes.}
    \label{fig:sim_compare_trajectory_projection}
\end{center}

The vertical projections in \figref{fig:sim_compare_trajectory_projection} resolve the altitude-tracking transients that are compressed in the three-dimensional view.  In both the $(x,z)$ and $(y,z)$ planes, the compared controllers approach the same ascending reference path, whereas the enlarged regions reveal different recovery profiles after the large initial offset.  The proposed CBDI trajectory remains closest to the reference in these local views, indicating a smaller transient spatial deviation than the baseline responses.

\begin{center}
    \centering
    \begin{minipage}{0.72\textwidth}
        \centering
        \includegraphics[width=0.95\linewidth]{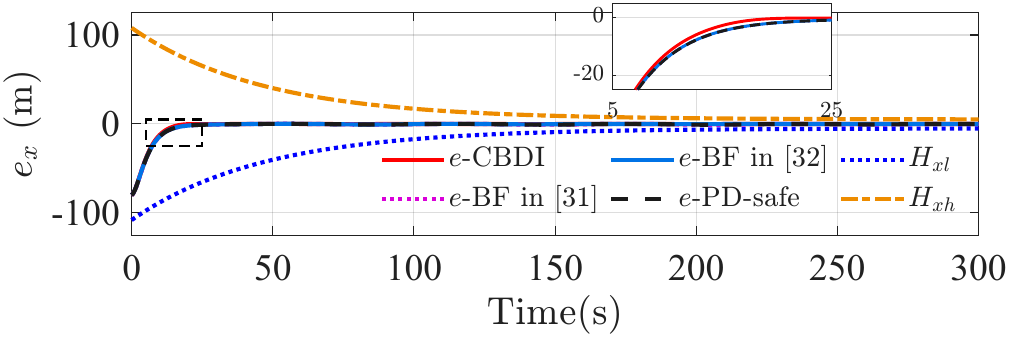}
    \end{minipage}\\[-1mm]
    \begin{minipage}{0.72\textwidth}
        \centering
        \includegraphics[width=0.95\linewidth]{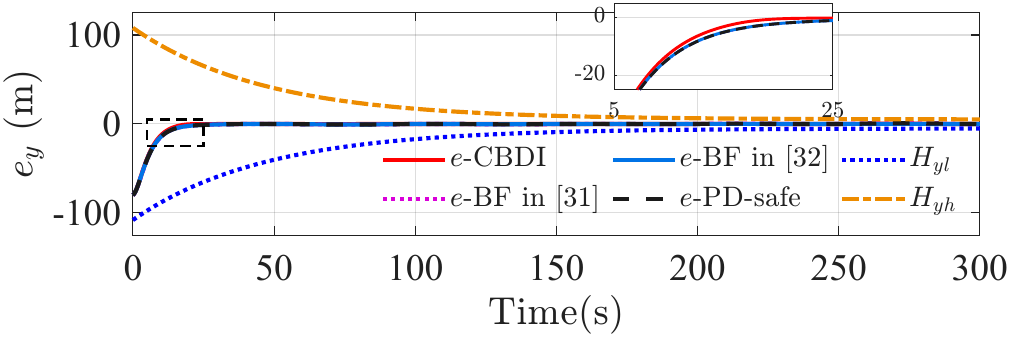}
    \end{minipage}\\[-1mm]
    \begin{minipage}{0.72\textwidth}
        \centering
        \includegraphics[width=0.95\linewidth]{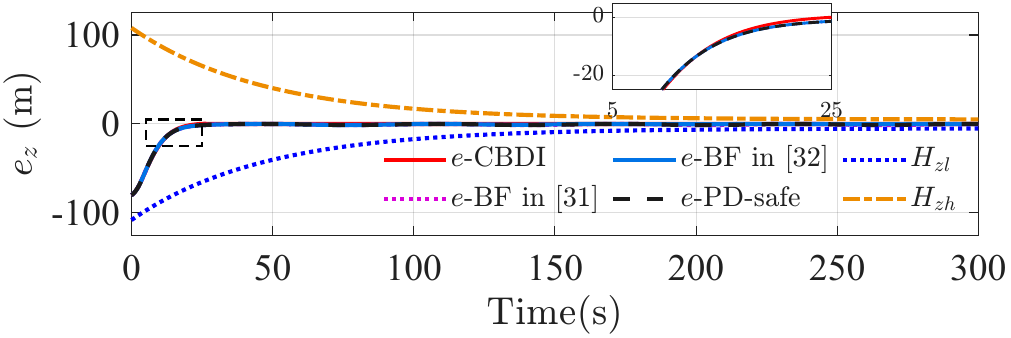}
    \end{minipage}
    \captionof{figure}{Position tracking error responses for $e_x,e_y,e_z$ under the four controllers.}
    \label{fig:sim_tracking_error_position}
\end{center}

\figref{fig:sim_tracking_error_position} shows the position tracking error responses relative to the prescribed tubes.  The large initial offsets are rapidly attenuated in the three position channels, and the proposed CBDI response remains strictly within the shrinking admissible tubes throughout the maneuver.  The enlarged views highlight the initial recovery phase, where the CBDI and comparison responses converge toward the tube center with different transient slopes.
\begin{center}
    \centering
    \begin{minipage}{0.72\textwidth}
        \centering
        \includegraphics[width=0.95\linewidth]{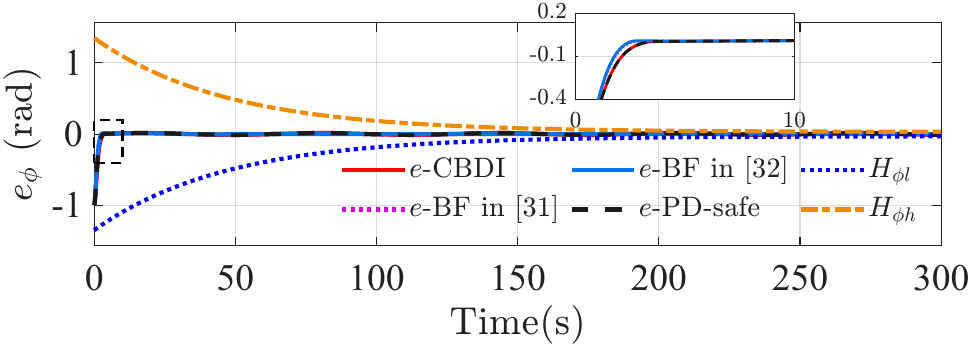}
    \end{minipage}\\[-1mm]
    \begin{minipage}{0.72\textwidth}
        \centering
        \includegraphics[width=0.95\linewidth]{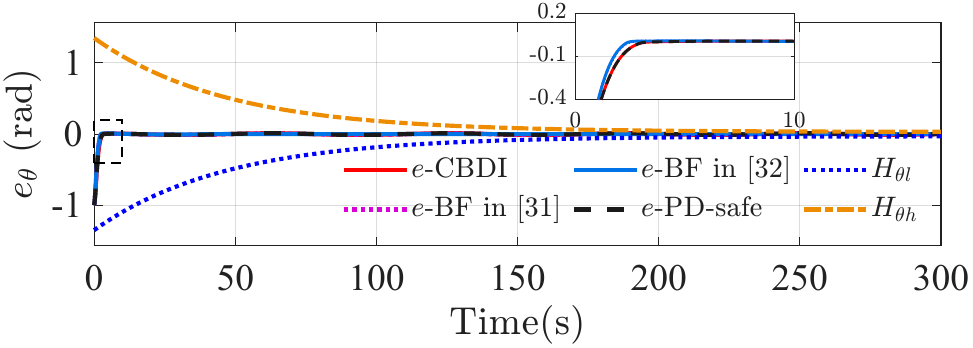}
    \end{minipage}\\[-1mm]
    \begin{minipage}{0.72\textwidth}
        \centering
        \includegraphics[width=0.95\linewidth]{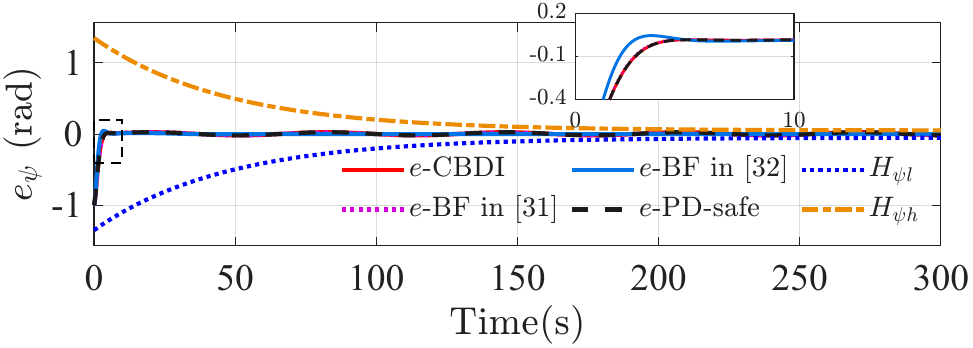}
    \end{minipage}
    \captionof{figure}{Attitude tracking error responses for $e_\phi,e_\theta,e_\psi$.}
    \label{fig:sim_tracking_error_attitude}
\end{center}

\figref{fig:sim_tracking_error_attitude} shows the attitude tracking error responses relative to the prescribed angular tubes.  The roll, pitch, and yaw errors are driven from their initial offsets to a neighborhood of zero while remaining inside the admissible envelopes.  The enlarged views show that the dominant differences occur in the first few seconds, during which the output-BF baseline exhibits a more pronounced overshoot, especially in the yaw channel, while the CBDI response follows a smoother recovery profile.  After the initial transient, all three attitude-error components remain close to zero under the imposed angular bounds.

\begin{center}
    \centering
    \begin{minipage}{0.72\textwidth}
        \centering
        \includegraphics[width=0.95\linewidth]{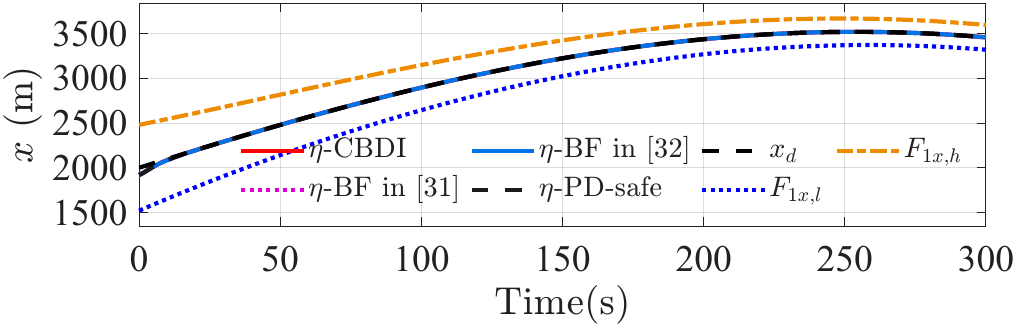}
    \end{minipage}\\[-1mm]
    \begin{minipage}{0.72\textwidth}
        \centering
        \includegraphics[width=0.95\linewidth]{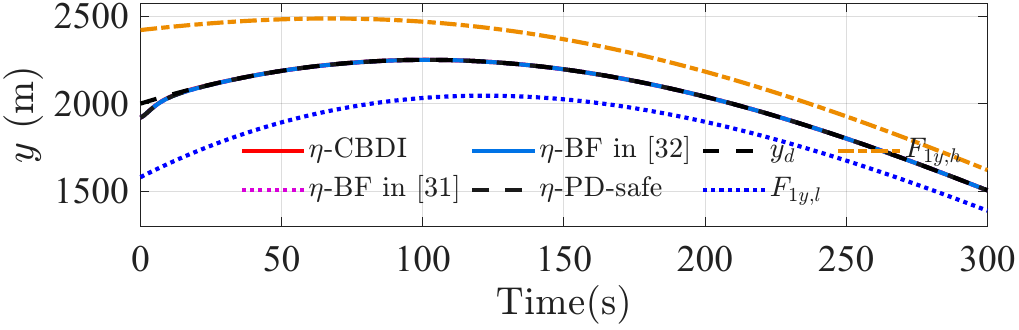}
    \end{minipage}\\[-1mm]
    \begin{minipage}{0.72\textwidth}
        \centering
        \includegraphics[width=0.95\linewidth]{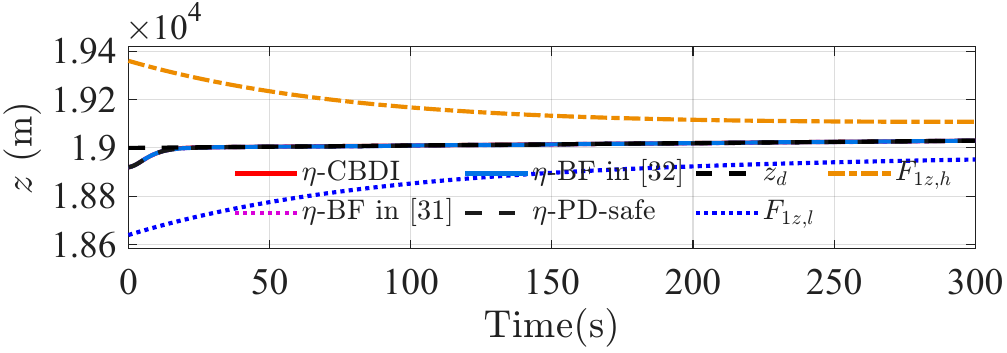}
    \end{minipage}
    \captionof{figure}{Position responses and admissible corridors for $x,y,z$.}
    \label{fig:sim_full_state_position}
\end{center}

\figref{fig:sim_full_state_position} shows the position responses under reference-centered admissible corridors.  The corridor widths decrease with time, making the output constraints more restrictive after the initial recovery phase while preserving strict reference admissibility.  The compared responses remain inside the prescribed position corridors throughout the maneuver, indicating that the tracking recovery is achieved without leaving the mission envelope.

\begin{center}
    \centering
    \begin{minipage}{0.72\textwidth}
        \centering
        \includegraphics[width=0.95\linewidth]{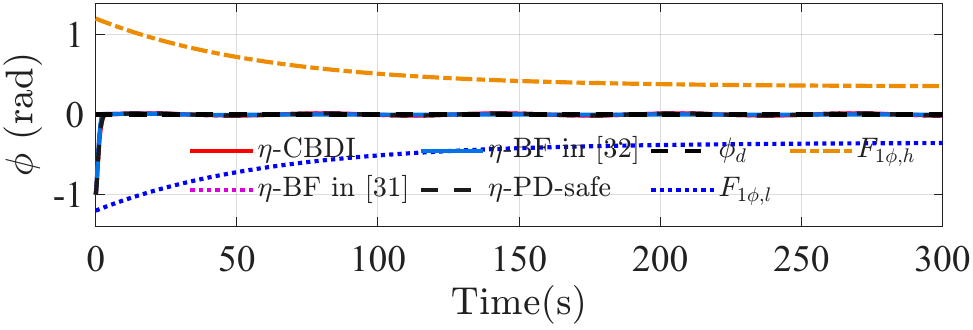}
    \end{minipage}\\[-1mm]
    \begin{minipage}{0.72\textwidth}
        \centering
        \includegraphics[width=0.95\linewidth]{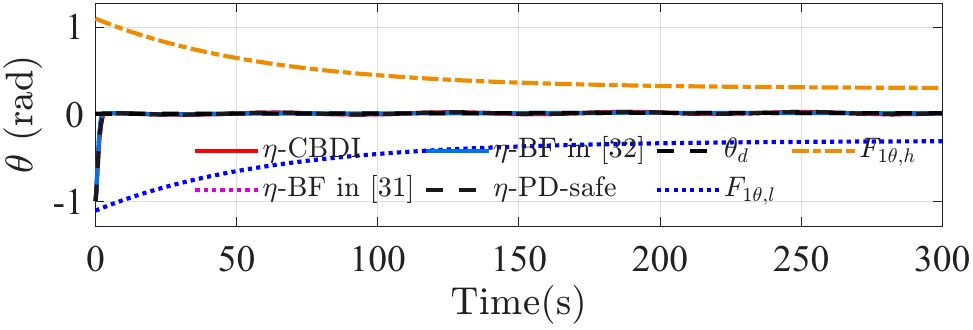}
    \end{minipage}\\[-1mm]
    \begin{minipage}{0.72\textwidth}
        \centering
        \includegraphics[width=0.95\linewidth]{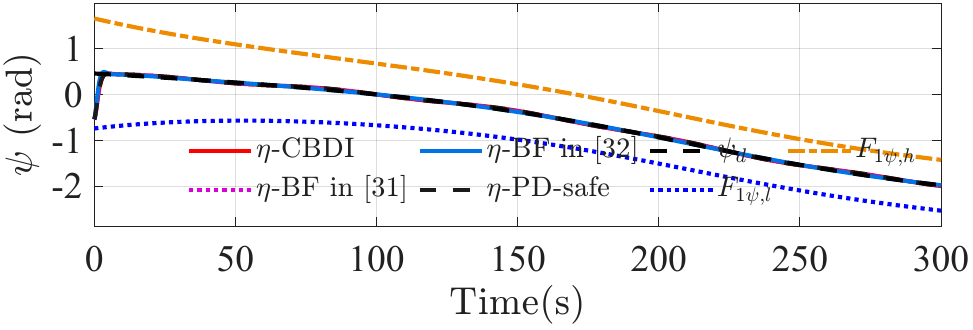}
    \end{minipage}
    \captionof{figure}{Attitude responses and admissible corridors for $\phi,\theta,\psi$.}
    \label{fig:sim_full_state_attitude}
\end{center}

\figref{fig:sim_full_state_attitude} shows the attitude responses under the prescribed admissible corridors.  The roll and pitch bounds define absolute safety envelopes, whereas the yaw corridor is centered on the commanded heading.  The compared responses remain inside these corridors throughout the maneuver, with the pitch trajectory staying well separated from the Euler singularity at $|\theta|=\pi/2$.

\begin{center}
    \centering
    \begin{minipage}{0.72\textwidth}
        \centering
        \includegraphics[width=0.95\linewidth]{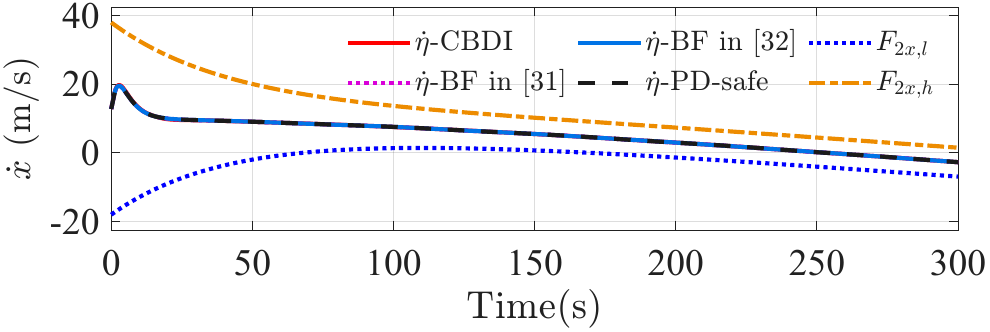}
    \end{minipage}\\[-1mm]
    \begin{minipage}{0.72\textwidth}
        \centering
        \includegraphics[width=0.95\linewidth]{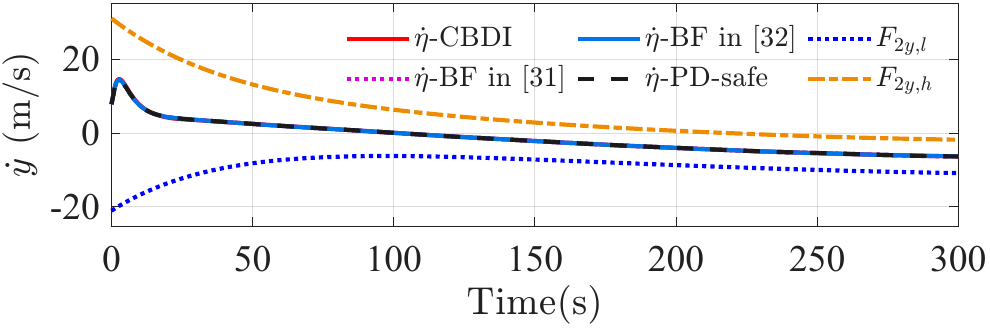}
    \end{minipage}\\[-1mm]
    \begin{minipage}{0.72\textwidth}
        \centering
        \includegraphics[width=0.95\linewidth]{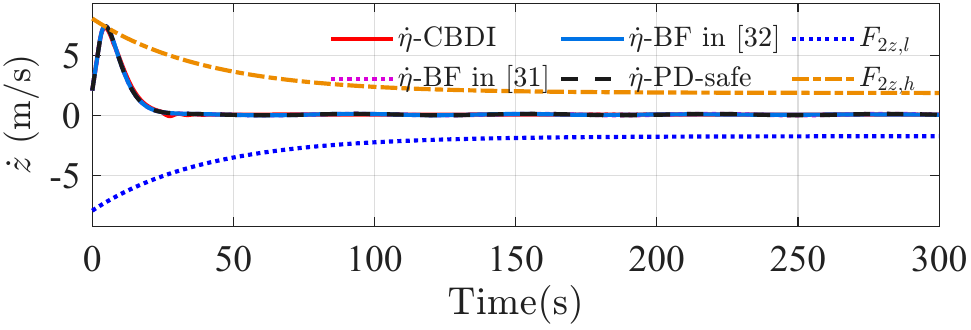}
    \end{minipage}
    \captionof{figure}{Translational rate responses and time-tightening corridors for $(\dot{x},\dot{y},\dot{z})$.}
    \label{fig:sim_rate_position}
\end{center}

\begin{center}
    \centering
    \begin{minipage}{0.72\textwidth}
        \centering
        \includegraphics[width=0.95\linewidth]{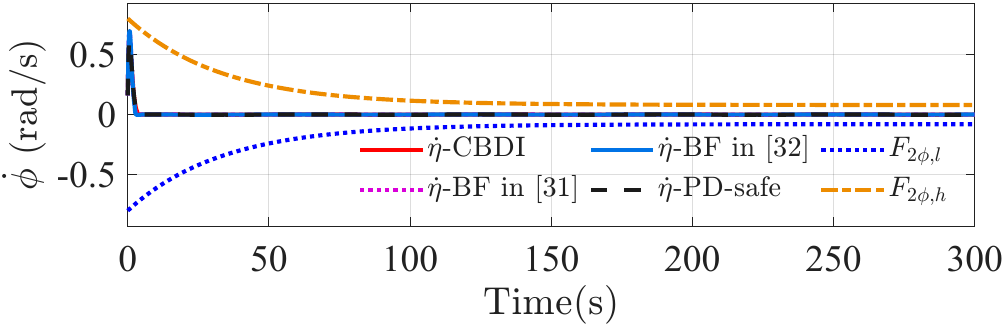}
    \end{minipage}\\[-1mm]
    \begin{minipage}{0.72\textwidth}
        \centering
        \includegraphics[width=0.95\linewidth]{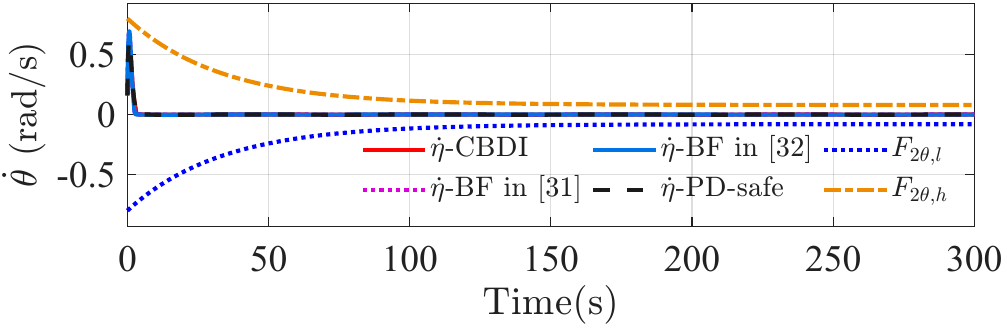}
    \end{minipage}\\[-1mm]
    \begin{minipage}{0.72\textwidth}
        \centering
        \includegraphics[width=0.95\linewidth]{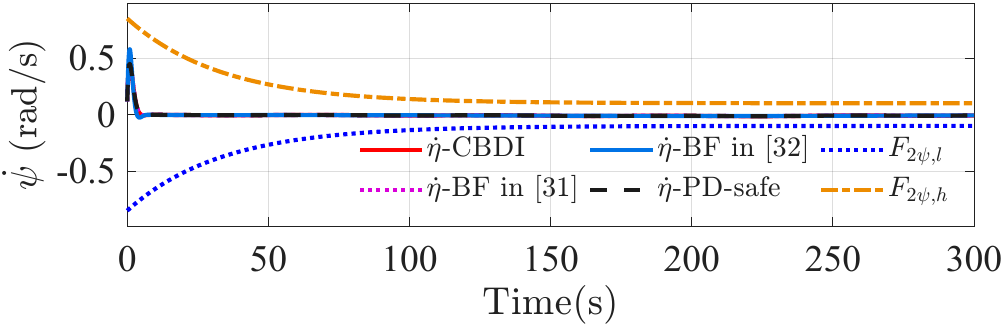}
    \end{minipage}
    \captionof{figure}{Angular-rate responses and time-tightening corridors for $(\dot{\phi},\dot{\theta},\dot{\psi})$.}
    \label{fig:sim_rate_attitude}
\end{center}

\figsref{fig:sim_rate_position}{fig:sim_rate_attitude} show the position-rate and Euler-rate responses under time-tightening admissible corridors.  The largest excursions occur during the initial recovery phase, particularly in the vertical position-rate and Euler-rate channels, and the responses subsequently decay toward moderate steady values.  All compared controllers remain inside the prescribed rate corridors, indicating that the tracking and output-corridor responses are not obtained through inadmissible translational or angular rates.  The rate layer therefore verifies the dynamic admissibility of the constrained maneuver in addition to the geometric admissibility shown above.

\begin{center}
    \centering
    \begin{minipage}{0.72\textwidth}
        \centering
        \includegraphics[width=0.95\linewidth]{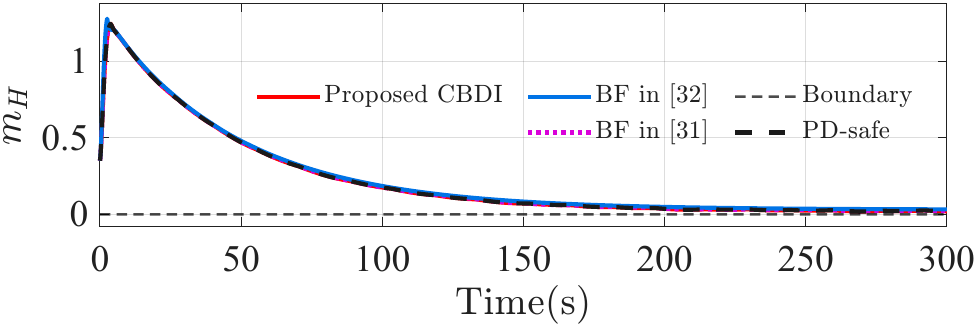}
    \end{minipage}\\[-1mm]
    \begin{minipage}{0.72\textwidth}
        \centering
        \includegraphics[width=0.95\linewidth]{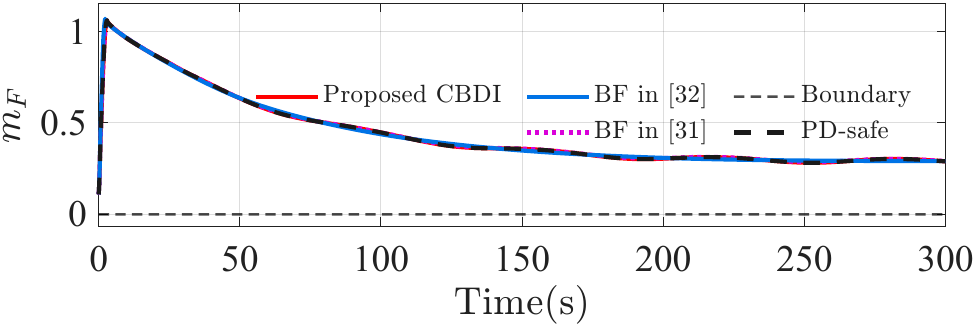}
    \end{minipage}\\[-1mm]
    \begin{minipage}{0.72\textwidth}
        \centering
        \includegraphics[width=0.95\linewidth]{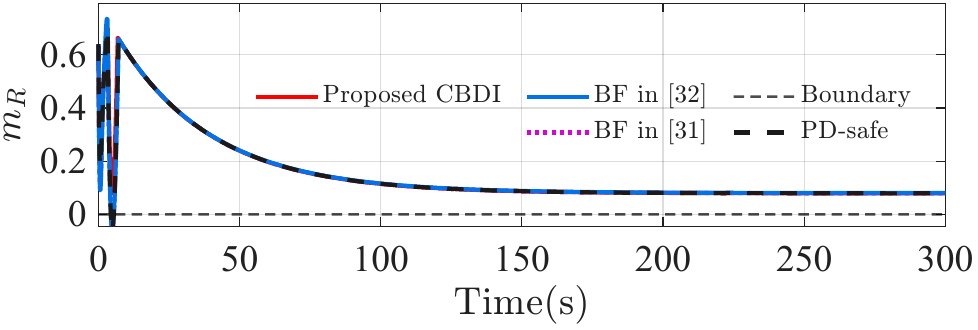}
    \end{minipage}
    \captionof{figure}{Minimum constraint margins for the tracking-error, output, and rate layers.}
    \label{fig:sim_constraint_margins}
\end{center}

\figref{fig:sim_constraint_margins} summarizes the worst-case distance to the admissible boundaries for the tracking-error, output, and rate layers.  The plotted margins are defined as the minimum lower- and upper-bound distance over all channels in the corresponding layer.
Positive values indicate that all channels remain in the strict interior of the corresponding constraint set.  The margin curves stay above zero throughout the maneuver, confirming simultaneous preservation of the prescribed tracking-error tubes, output corridors, and rate corridors.  The rate margin is the smallest among the three layers, identifying the rate envelope as the most restrictive dynamic constraint in this simulation.

\begin{center}
    \centering
    \begin{minipage}{0.72\textwidth}
        \centering
        \includegraphics[width=0.95\linewidth]{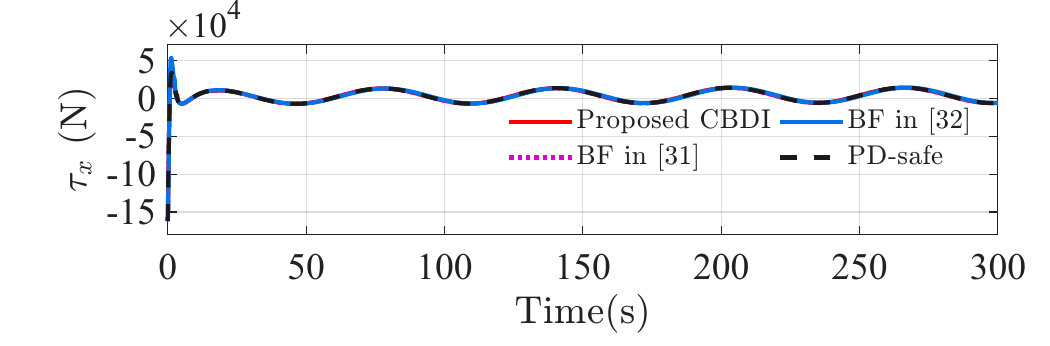}
        \\[-1mm]
        \includegraphics[width=0.95\linewidth]{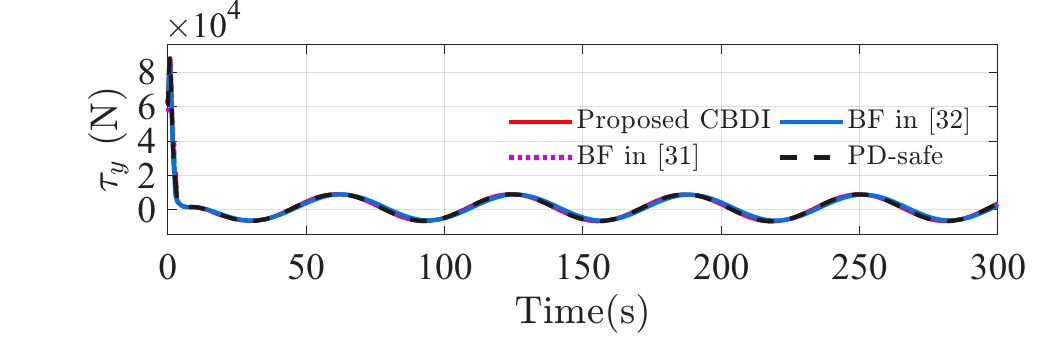}
        \\[-1mm]
        \includegraphics[width=0.95\linewidth]{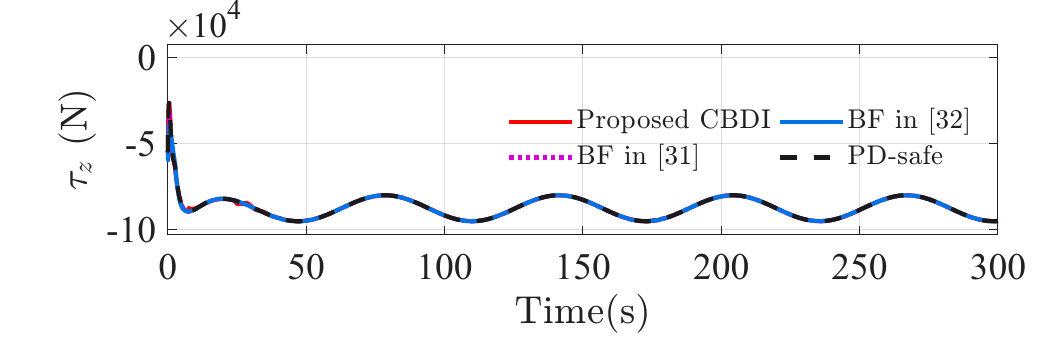}
        \captionof{figure}{Translational control inputs $(\tau_x,\tau_y,\tau_z)$.}
        \label{fig:sim_control_force}
    \end{minipage}
\end{center}

\begin{center}
    \centering
    \begin{minipage}{0.72\textwidth}
        \centering
        \includegraphics[width=0.95\linewidth]{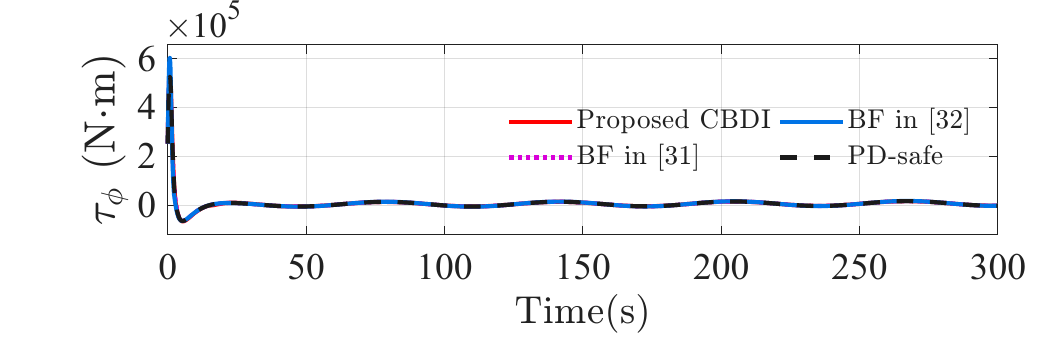}
        \\[-1mm]
        \includegraphics[width=0.95\linewidth]{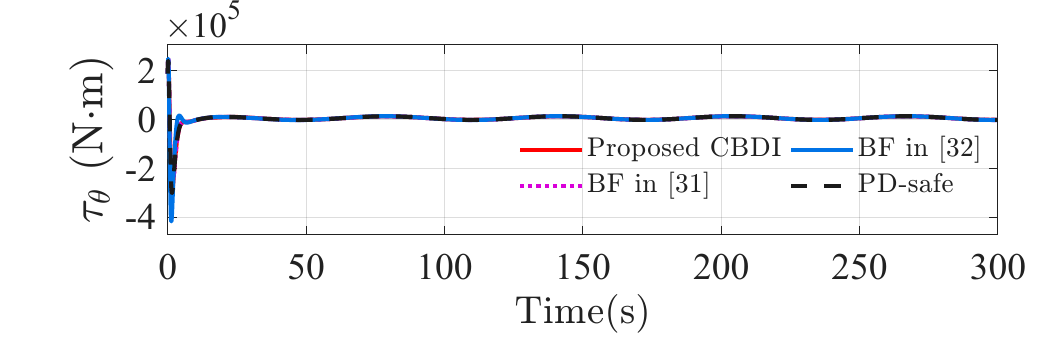}
        \\[-1mm]
        \includegraphics[width=0.95\linewidth]{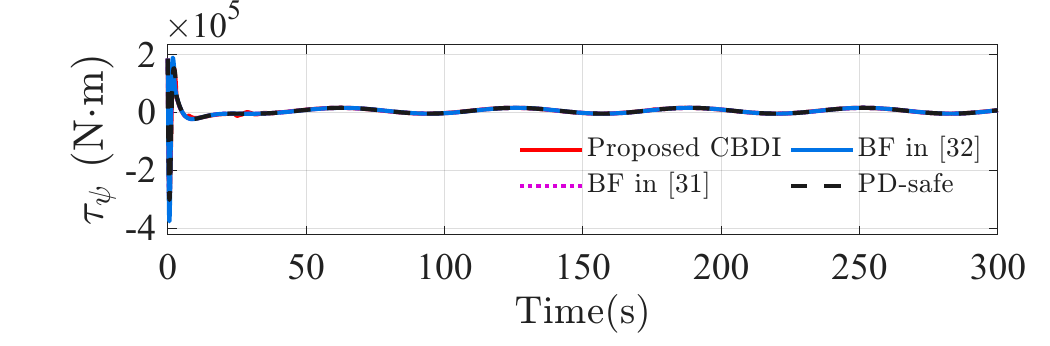}
        \captionof{figure}{Rotational control inputs $(\tau_\phi,\tau_\theta,\tau_\psi)$.}
        \label{fig:sim_control_moment}
    \end{minipage}
\end{center}

\figsref{fig:sim_control_force}{fig:sim_control_moment} show the body-frame force and moment commands generated during the nominal constrained maneuver.  The dominant peaks occur during the initial recovery phase, when the controller compensates for the large initial position and attitude offsets.  After this transient, the commands settle into bounded oscillatory profiles.  These residual oscillations are consistent with the sinusoidal reference motion, aerodynamic coupling, and persistent disturbance terms in the airship model.  The comparable input levels across the four controllers indicate that the improved constraint behavior of CBDI is not obtained through sustained excessive actuation.

\begin{center}
    \centering
    \includegraphics[width=0.72\textwidth]{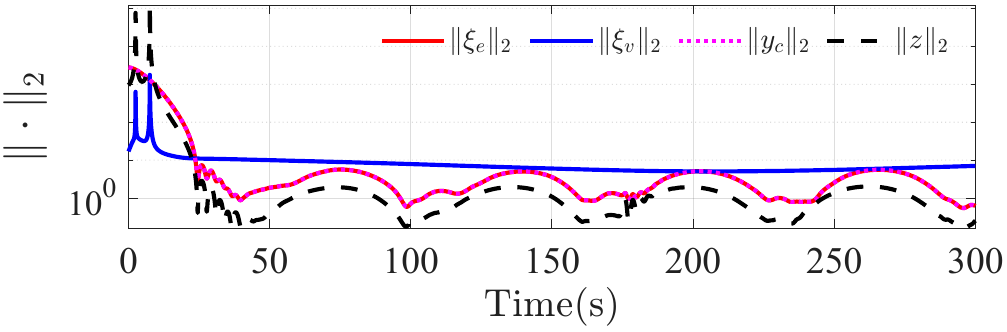}
    \captionof{figure}{Norms of the CBDI transformed coordinates under the proposed controller.}
    \label{fig:sim_transformed_variable_norms}
\end{center}

\figref{fig:sim_transformed_variable_norms} reports the Euclidean norms of the CBDI transformed coordinates.  All four quantities remain bounded during the maneuver, with the largest variations concentrated in the initial recovery phase.  The subsequent bounded oscillations are consistent with the time-varying reference and persistent disturbance terms.  These responses provide the transformed-coordinate counterpart of the positive constraint margins observed above: the original tracking-error, output, and rate variables remain admissible because the corresponding barrier coordinates do not diverge.

A further simulation examines the response to a finite-duration gust disturbance.  The plant model, reference trajectory, controller gains, and constraint schedules are kept identical to the nominal case.  A smooth wind-gust pulse is added to the nominal disturbance over $80\,\mathrm{s}\le t\le110\,\mathrm{s}$, with peak generalized force and moment components $\bm d_{g,F}=[1.8,-1.2,0.6]^{\mathrm T}\times10^4\,\mathrm{N}$ and $\bm d_{g,M}=[0.20,-0.15,0.25]^{\mathrm T}\times10^4\,\mathrm{N\,m}$. The pulse is applied through a smooth window to avoid discontinuous forcing.  The shaded interval in the following gust-response figures marks the active disturbance window.  Recovery is evaluated using the thresholds $\|\bm e_p\|<0.5\,\mathrm{m}$ and $\|\bm e_a\|<0.035\,\mathrm{rad}$ after the gust vanishes.

\begin{center}
    \centering
    \includegraphics[width=0.64\textwidth]{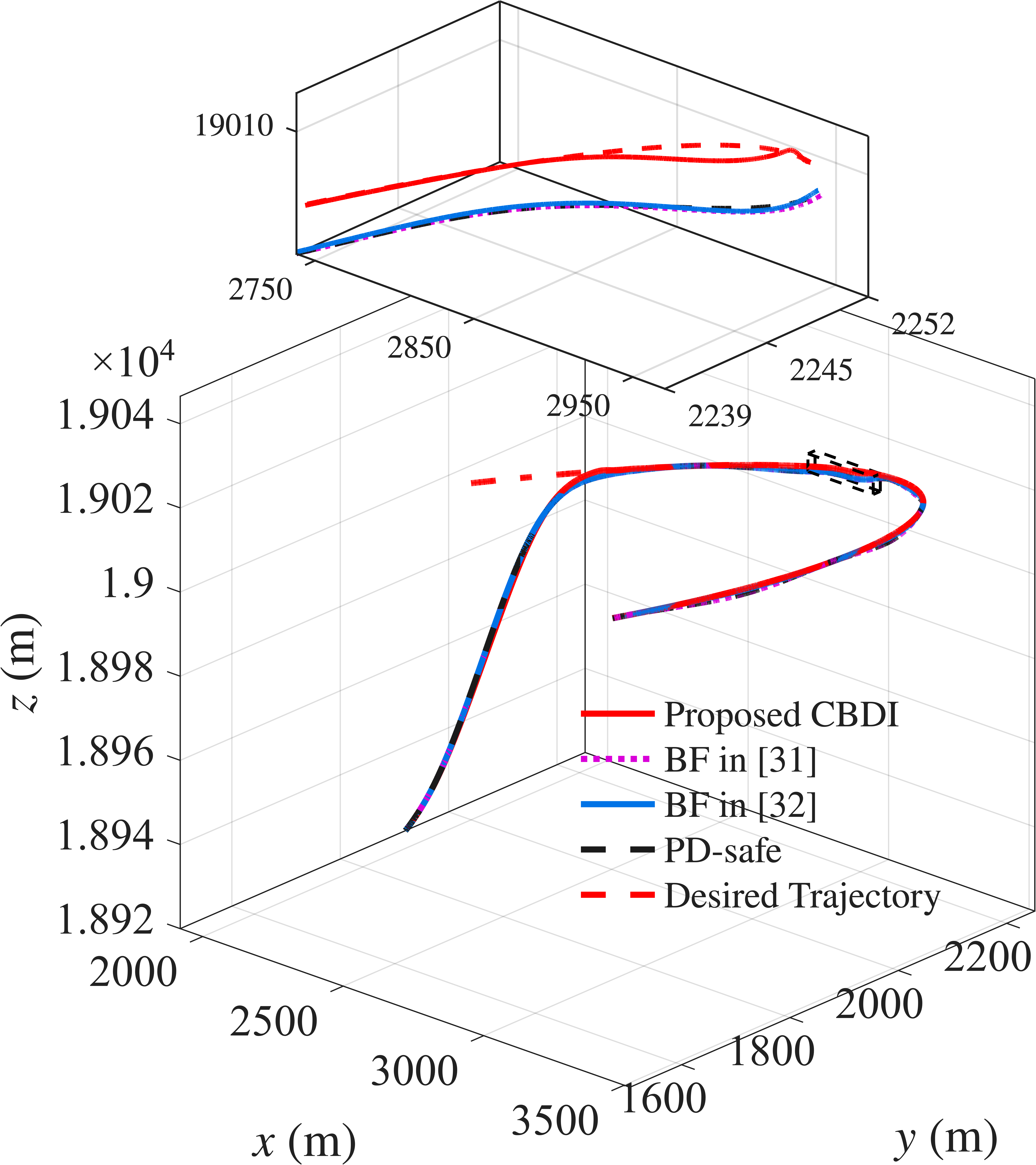}
    \captionof{figure}{Three-dimensional trajectory comparison in the transient gust-disturbance test.}
    \label{fig:sim_gust_trajectory_3d}
\end{center}

\figref{fig:sim_gust_trajectory_3d} shows the spatial response under the transient gust.  Since the disturbance is introduced after the initial recovery phase, the local deviation around the highlighted segment reflects the imposed external load.  The large-scale trajectories remain close to the commanded path, while the enlarged view reveals controller-dependent separation during the gust response.  The proposed CBDI trajectory exhibits the smallest local departure from the desired path in this view.

\begin{center}
    \centering
    \includegraphics[width=0.65\linewidth]{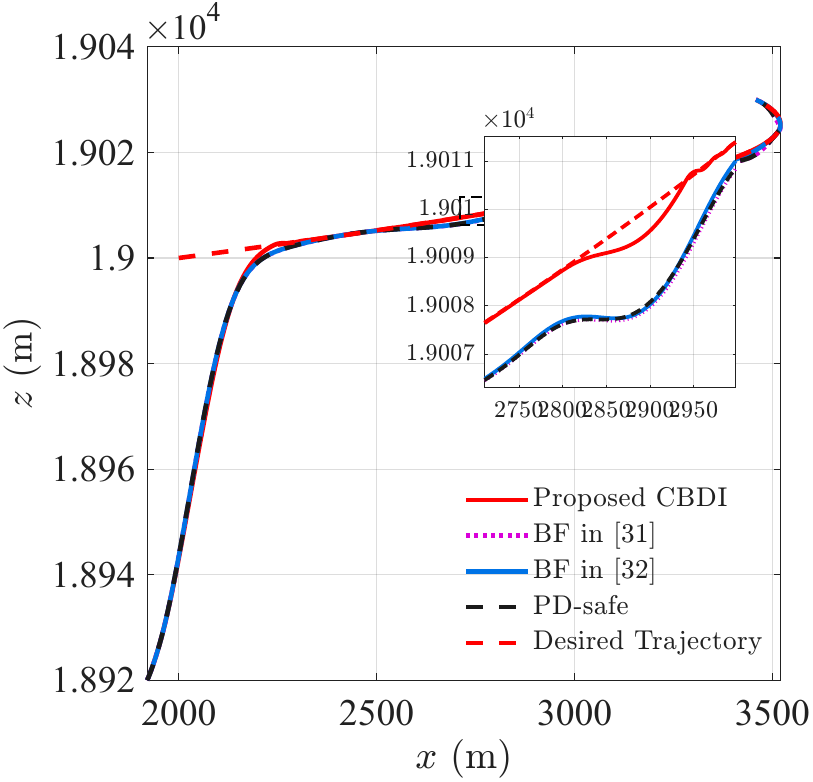}\\[-1mm]
    \includegraphics[width=0.65\linewidth]{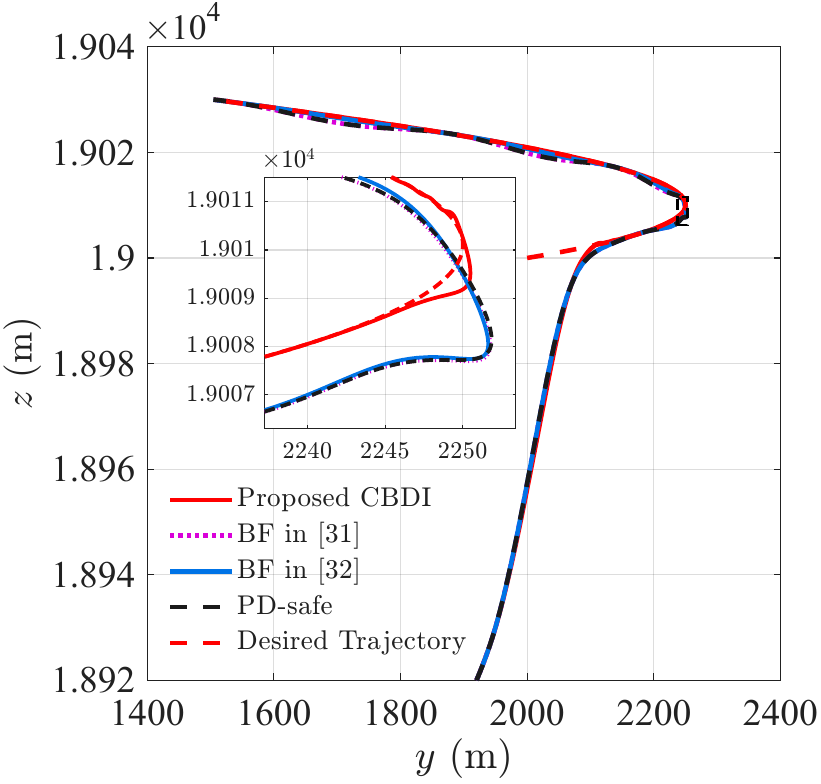}
    \captionof{figure}{Two-dimensional trajectory projections in the transient gust-disturbance test.}
    \label{fig:sim_gust_trajectory_projection}
\end{center}

The vertical projections in \figref{fig:sim_gust_trajectory_projection} resolve the gust-induced altitude deviations in the $(x,z)$ and $(y,z)$ planes.  The enlarged regions show that the disturbance produces a localized departure from the reference followed by recovery toward the commanded trajectory.  Compared with the baseline responses, the CBDI curve remains closer to the desired path in the local projection views, indicating improved spatial recovery under the same transient load.

\begin{center}
    \centering
    \begin{minipage}{0.72\textwidth}
        \centering
        \includegraphics[width=0.95\linewidth]{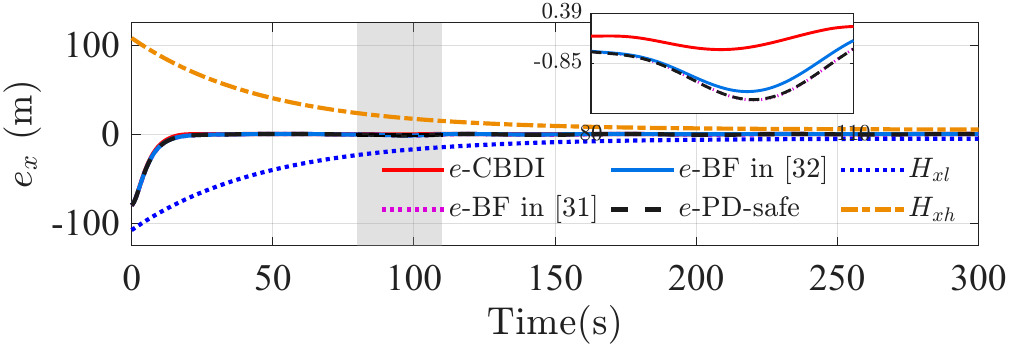}
    \end{minipage}\\[-1mm]
    \begin{minipage}{0.72\textwidth}
        \centering
        \includegraphics[width=0.95\linewidth]{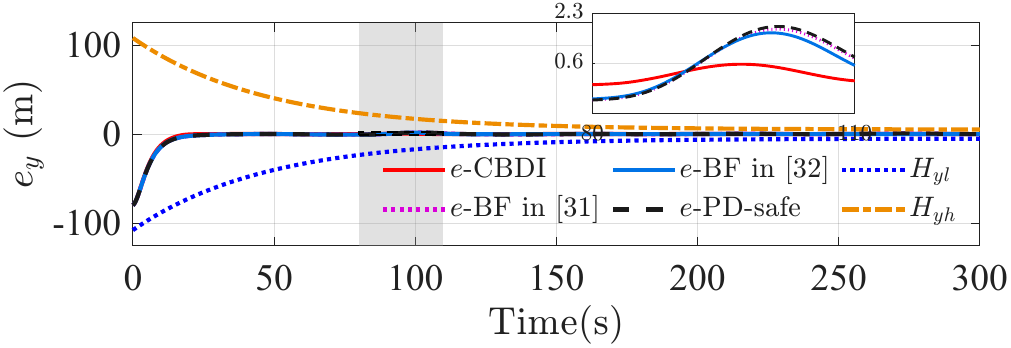}
    \end{minipage}\\[-1mm]
    \begin{minipage}{0.72\textwidth}
        \centering
        \includegraphics[width=0.95\linewidth]{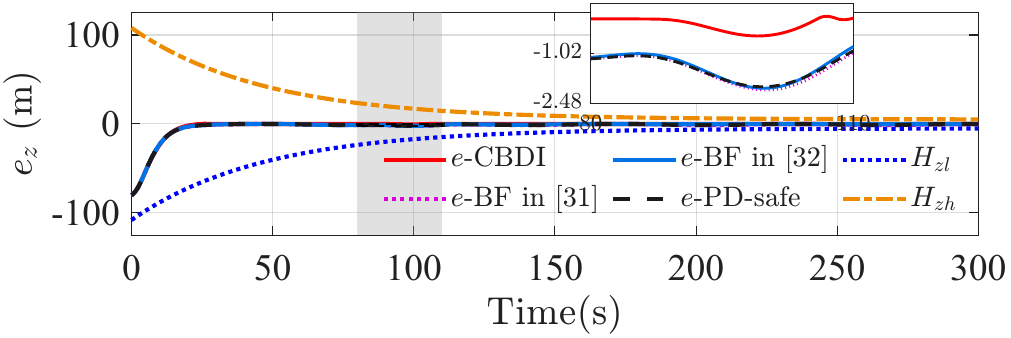}
    \end{minipage}
    \captionof{figure}{Position tracking error responses and prescribed bounds for $(e_x,e_y,e_z)$ in the transient gust-disturbance test.}
    \label{fig:sim_gust_tracking_error_position}
\end{center}

\figref{fig:sim_gust_tracking_error_position} shows that the gust produces a visible but bounded position-error excursion. The proposed CBDI controller limits the position-error norm to about $0.88\,\mathrm{m}$ during the gust interval, whereas the output-BF, tracking-error-BF, and PD-safe baselines reach about $3.23\,\mathrm{m}$, $3.02\,\mathrm{m}$, and $3.21\,\mathrm{m}$, respectively. Thus, the proposed design reduces the gust-induced position excursion by about a factor of three relative to the baselines while preserving the same prescribed funnel.

\begin{center}
    \centering
    \begin{minipage}{0.72\textwidth}
        \centering
        \includegraphics[width=0.95\linewidth]{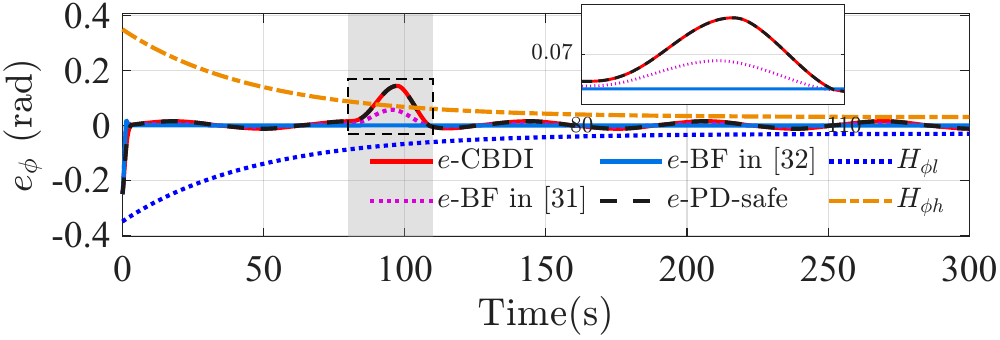}
    \end{minipage}\\[-1mm]
    \begin{minipage}{0.72\textwidth}
        \centering
        \includegraphics[width=0.95\linewidth]{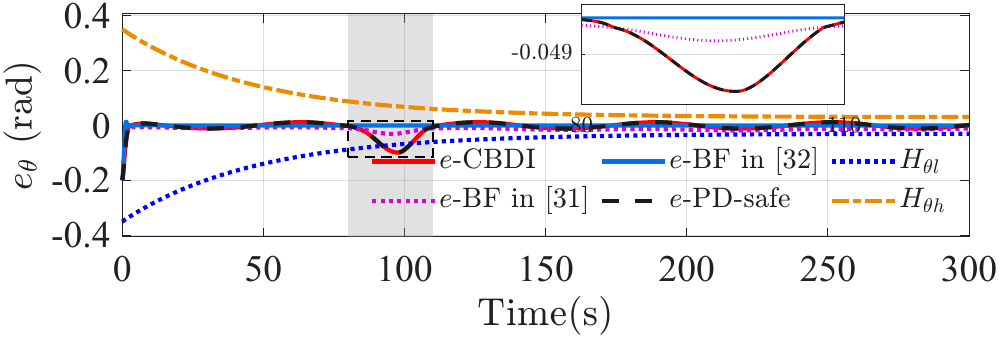}
    \end{minipage}\\[-1mm]
    \begin{minipage}{0.72\textwidth}
        \centering
        \includegraphics[width=0.95\linewidth]{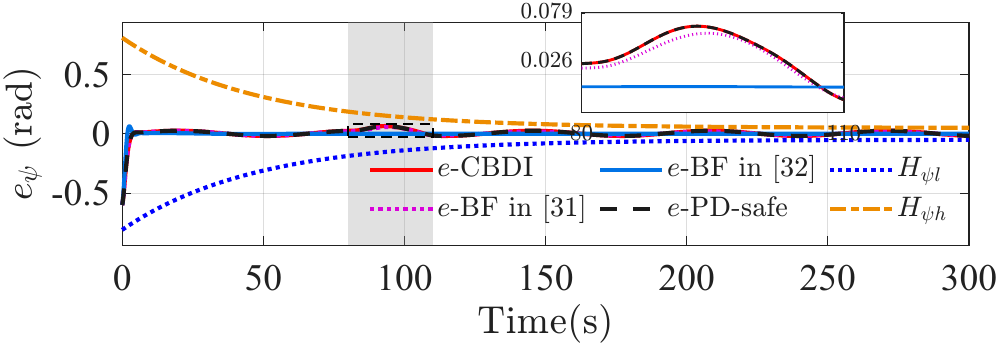}
    \end{minipage}
    \captionof{figure}{Attitude tracking-error responses and prescribed bounds for $(e_\phi,e_\theta,e_\psi)$ in the transient gust-disturbance test.}
    \label{fig:sim_gust_tracking_error_attitude}
\end{center}

\figref{fig:sim_gust_tracking_error_attitude} shows the attitude tracking-error responses under the same gust disturbance.  The force--moment pulse excites the attitude channels both directly and through translational--rotational coupling.  The CBDI response remains inside the prescribed angular tubes and returns to a small neighborhood of zero after the gust interval, without a persistent pitch or yaw offset.  Together with the position-error responses in \figref{fig:sim_gust_tracking_error_position}, these results indicate that CBDI maintains a balanced position--attitude recovery under the same external load.

\begin{center}
    \centering
    \begin{minipage}{0.72\textwidth}
        \centering
        \includegraphics[width=0.95\linewidth]{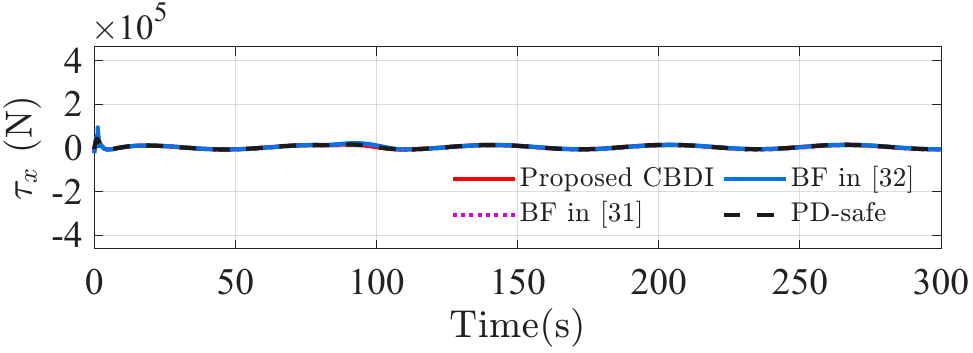}
    \end{minipage}\\[-1mm]
    \begin{minipage}{0.72\textwidth}
        \centering
        \includegraphics[width=0.95\linewidth]{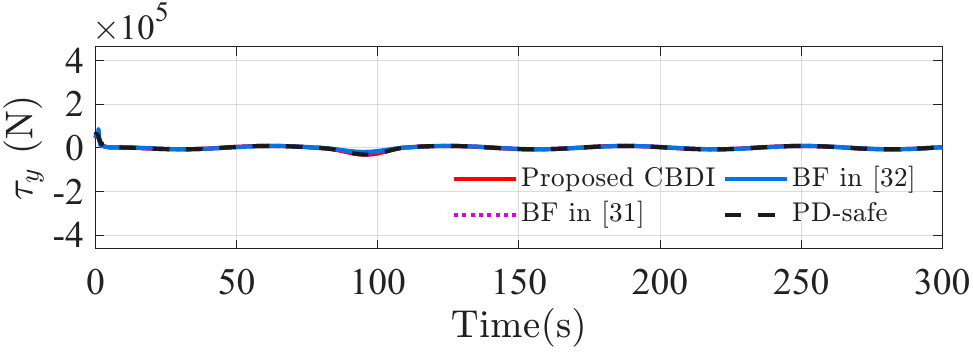}
    \end{minipage}\\[-1mm]
    \begin{minipage}{0.72\textwidth}
        \centering
        \includegraphics[width=0.95\linewidth]{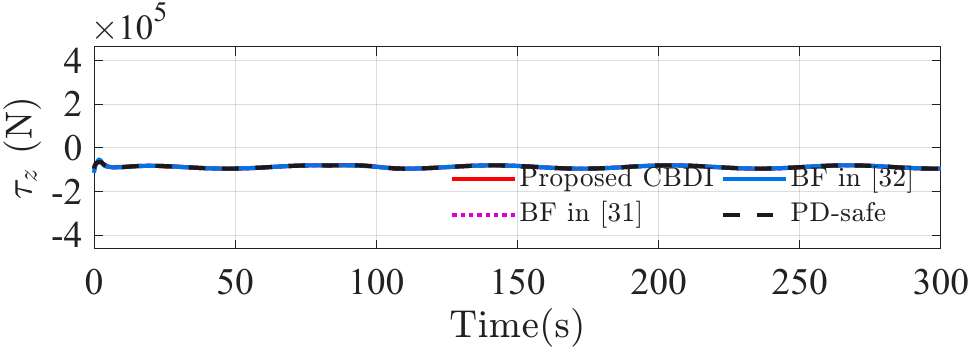}
    \end{minipage}
    \captionof{figure}{Translational control inputs $(\tau_x,\tau_y,\tau_z)$ in the transient gust-disturbance test.}
    \label{fig:sim_gust_control_force}
\end{center}

\begin{center}
    \centering
    \begin{minipage}{0.72\textwidth}
        \centering
        \includegraphics[width=0.95\linewidth]{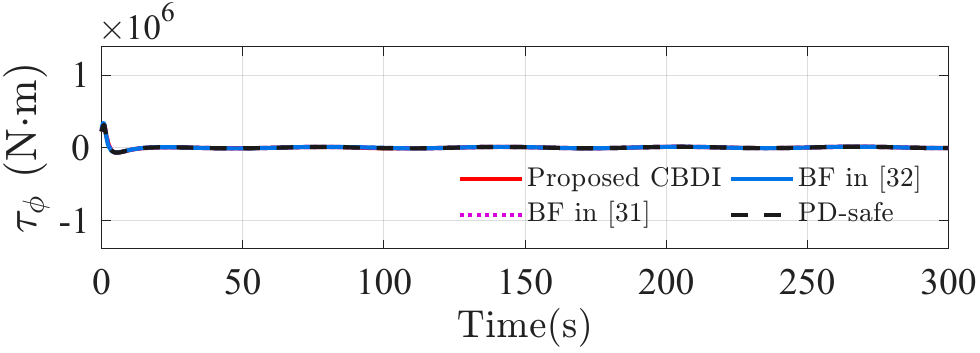}
    \end{minipage}\\[-1mm]
    \begin{minipage}{0.72\textwidth}
        \centering
        \includegraphics[width=0.95\linewidth]{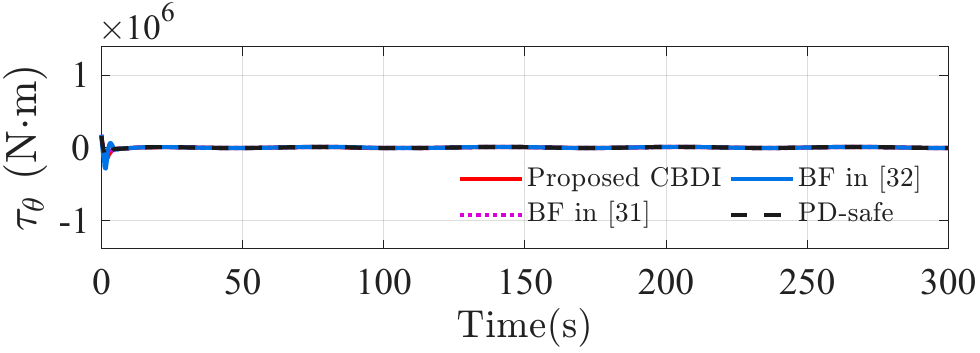}
    \end{minipage}\\[-1mm]
    \begin{minipage}{0.72\textwidth}
        \centering
        \includegraphics[width=0.95\linewidth]{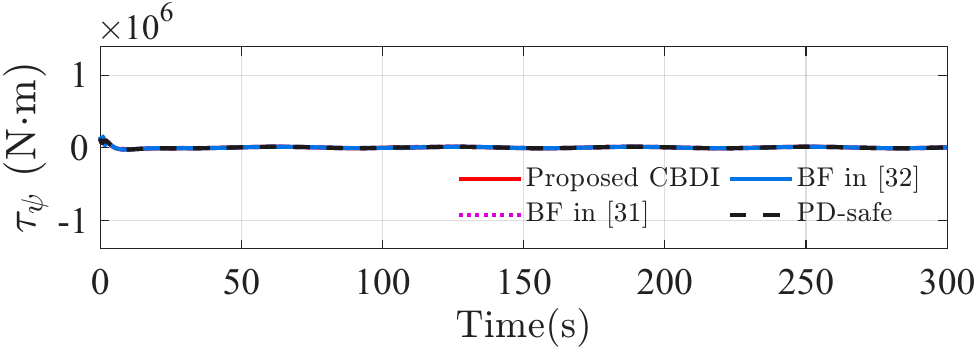}
    \end{minipage}
    \captionof{figure}{Rotational control inputs $(\tau_\phi,\tau_\theta,\tau_\psi)$ in the transient gust-disturbance test.}
    \label{fig:sim_gust_control_moment}
\end{center}

\figsref{fig:sim_gust_control_force}{fig:sim_gust_control_moment} show the force and moment commands during the gust test. All controllers keep the translational and rotational inputs bounded, with only moderate variations around the active disturbance interval. The proposed CBDI therefore improves post-gust recovery without requiring visibly larger actuation than the baseline controllers.

\begin{center}
    \centering
    \includegraphics[width=0.72\textwidth]{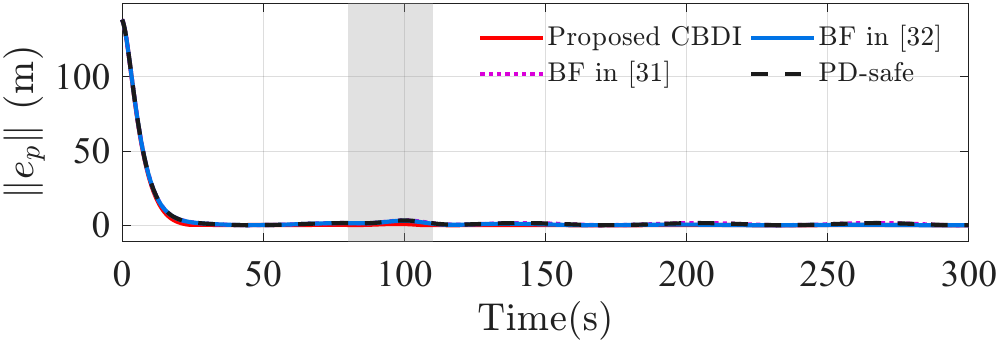}\\[-1mm]
    \includegraphics[width=0.72\textwidth]{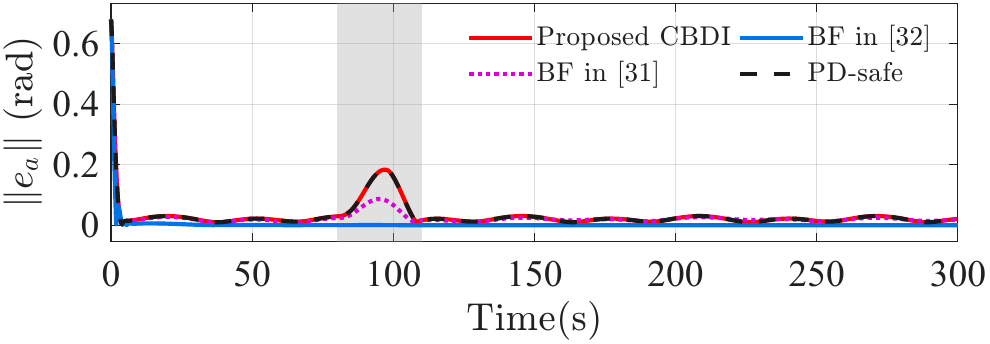}
    \captionof{figure}{Position and attitude tracking-error norm responses in the transient gust-disturbance test.}
    \label{fig:sim_gust_error_norms}
\end{center}

\figref{fig:sim_gust_error_norms} shows the position- and attitude-error norms under the transient gust, with the shaded interval marking the active disturbance window.  CBDI keeps the position-error norm small during and after the gust, consistent with the trajectory responses above.  Its attitude-error norm shows a temporary bounded increase during gust rejection and then returns close to its pre-gust level, indicating recovery without a persistent attitude offset.

\begin{center}
    \centering
    \includegraphics[width=0.61\textwidth]{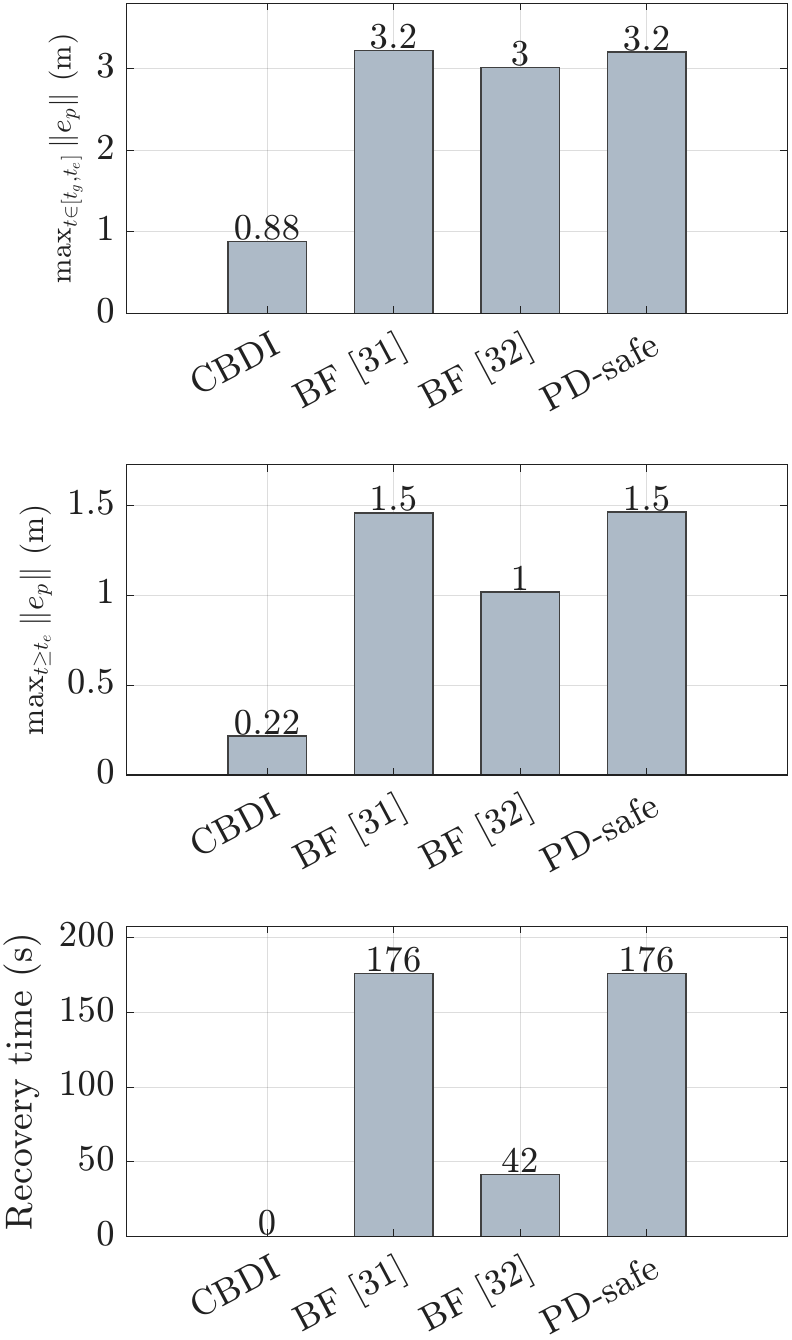}
    \captionof{figure}{Gust-response summary: peak error norms during the gust interval and recovery time after the gust ends.}
    \label{fig:sim_gust_recovery_summary}
\end{center}

\figref{fig:sim_gust_recovery_summary} summarizes the gust response using the peak position error norms during and after the disturbance window and the post-gust recovery time.  CBDI has zero post-gust recovery time under the selected thresholds, whereas the tracking-error-BF, output-BF, and PD-safe baselines require about $176\,\mathrm{s}$, $42\,\mathrm{s}$, and $176\,\mathrm{s}$, respectively.  The post-gust position error peak is also smaller for CBDI, about $0.22\,\mathrm{m}$, than for the tracking-error-BF, output-BF, and PD-safe baselines, about $1.50\,\mathrm{m}$, $1.00\,\mathrm{m}$, and $1.50\,\mathrm{m}$, respectively.  These metrics show that CBDI reduces the gust-induced excursion and shortens recovery under the same external load.

\section{Conclusion}\label{sec:conclusion}

This paper developed a composite-barrier dynamic inversion framework for constrained trajectory tracking of 6-DOF unmanned airships.  By embedding tracking-error, output, and rate constraints into a unified barrier-coordinate formulation, the proposed CBDI design yields a constraint-compatible acceleration command that can be realized through Newton--Euler dynamic inversion.  Lyapunov analysis establishes bounded transformed states, forward invariance of the original constraint sets, and asymptotic tracking convergence.  The resulting framework provides a systematic way to enforce simultaneous kinematic and rate constraints within a dynamic inversion control architecture.  Future work will extend the approach to actuator allocation, wind-field uncertainty, and flight experiments.

\section*{Funding Sources}

This work was partially supported by Sceye Inc.

\bibliography{refs}

\end{document}